\documentclass[accepted]{uai2027}

\usepackage[british]{babel}
\usepackage{microtype}

\usepackage{mathtools}
\usepackage{amssymb}
\usepackage{amsthm}

\usepackage{graphicx}
\usepackage{booktabs}
\usepackage{xcolor}
\usepackage{algorithm}
\usepackage{algorithmic}
\usepackage{tikz}
\usetikzlibrary{arrows.meta, positioning, calc, fit, backgrounds}

\usepackage{natbib}
\usepackage{hyperref}
\usepackage[capitalize,noabbrev]{cleveref}

\theoremstyle{plain}
\newtheorem{theorem}{Theorem}
\newtheorem{proposition}{Proposition}
\newtheorem{lemma}{Lemma}
\theoremstyle{remark}
\newtheorem{remark}{Remark}

\DeclareMathOperator{\intdom}{int\,dom}
\newcommand{\lamb}{\boldsymbol{\lambda}}
\newcommand{\Lamb}{\Lambda}
\newcommand{\Pv}{\mathcal{P}}
\newcommand{\Vf}{\mathcal{V}}
\newcommand{\Cc}{\mathsf{C}}
\newcommand{\Ac}{\mathsf{A}}
\newcommand{\Aset}{\mathcal{A}}
\newcommand{\Qset}{\mathcal{Q}}
\newcommand{\E}{\mathbb{E}}
\newcommand{\R}{\mathbb{R}}
\newcommand{\ind}{\mathbf{1}}
\newcommand{\ACC}{\textsc{accept}}
\newcommand{\REJ}{\textsc{reject}}
\newcommand{\CON}{\textsc{continue}}
\newcommand{\Tmax}{T_{\max}}
\newcommand{\Df}{D_f}
\newcommand{\KL}{D_{\mathrm{KL}}}
\newcommand{\Rstar}{R^{\star}}
\newcommand{\rhostar}{\rho^{\star}}
\newcommand{\atil}{\tilde{\alpha}}
\newcommand{\lhat}{\hat{\ell}_{\lamb}}
\newcommand{\om}{\omega^{(m)}}
\newcommand{\rltt}[1]{\textcolor{blue}{$\blacktriangleright$\ #1}}

\title{Robust Calibration of Interactive Verification Systems for LLM Agents}

\author[1]{\href{mailto:tom@kprs.io}{Tom Kuipers}}
\author[1]{\href{mailto:a.farzaneh@northeastern.edu}{Amirmohammad Farzaneh}}
\author[1]{\href{mailto:o.simeone@northeastern.edu}{Osvaldo Simeone}}
\affil[1]{%
  Institute for Intelligent Networked Systems (INSI)\\
  Northeastern University London\\
  London, UK
}

\begin{document}
\maketitle

\begin{abstract}
  Large language model (LLM) agents often generate their responses based on external content, such as retrieved passages and tool outputs, which an attacker can poison. We study an interactive protocol in which an uncertified verifier, such as an LLM judge, interrogates the agent over several rounds to reach a conclusion about the validity of the response. We focus on the problem of calibrating the verifier's decision to ensure that the verification error stays below a target level with high probability, even when the content channel is attacked. Modelling the attack as any content channel within an $f$-divergence ball around the nominal channel, we first show via convex duality that the worst-case risk is bounded by the nominal expectation of a robustified loss. Based on this observation, we introduce robust Learn-then-Test (RLTT), a calibration procedure that uses only clean calibration data; the attack affects only test data. In experiments on GSM8K, SST-2, and ProofWriter, with LLM and symbolic verifiers, the baseline Learn-then-Test (LTT) violates its guarantee under KL attack budgets as small as $0.01$, whereas RLTT meets it whenever its design radius covers the attack.
\end{abstract}

\section{Introduction}
\label{sec:intro}

Large language model (LLM) agents rarely answer from their parameters alone. Notably, retrieval-augmented generation (RAG) conditions the response on passages retrieved from an external corpus \citep{lewis2020retrieval}, and ReAct-style agents interleave reasoning with tool calls whose outputs re-enter the context \citep{yao2023react}. The agent treats this external content as trusted, which makes it an attack surface. Instructions or fabricated evidence planted in a web page, a document, or a tool output can redirect the agent without any access to the user or to the model \citep{greshake2023not, liu2024formalizing}, and a few poisoned passages in a large corpus can steer RAG answers to a target chosen by the attacker \citep{zou2025poisonedrag}.

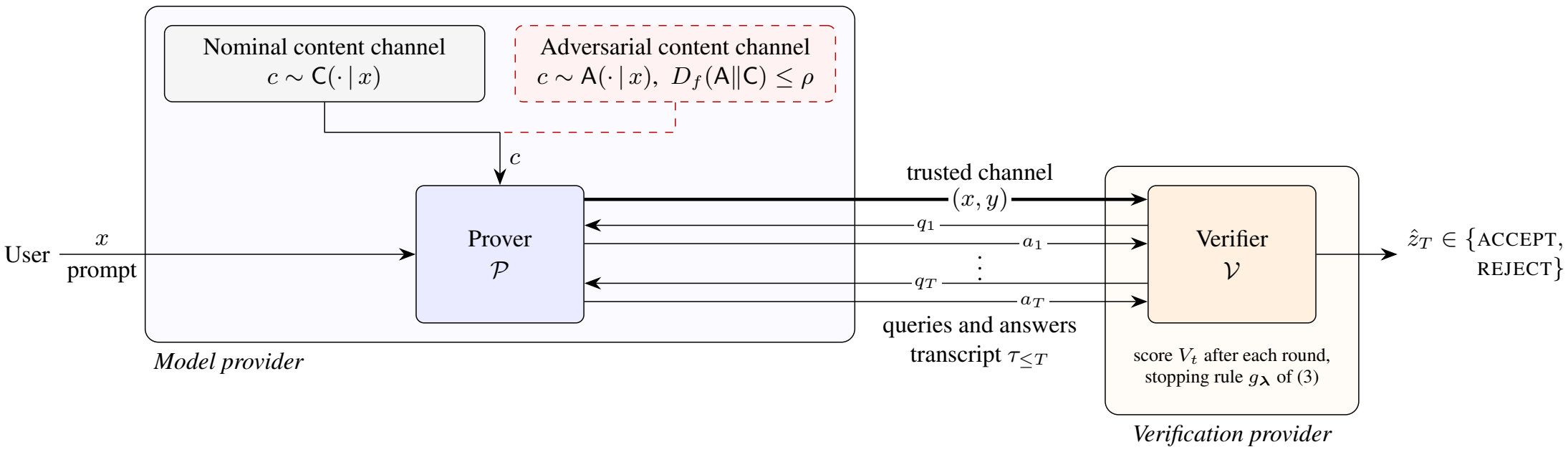
\begin{figure*}[t]
  \centering
  \resizebox{0.85\textwidth}{!}{%
  \begin{tikzpicture}[
      >={Stealth[length=2.2mm]},
      box/.style={draw, rounded corners=3pt, minimum height=18mm, minimum width=22mm, align=center, font=\small},
      chan/.style={draw, rounded corners=3pt, minimum height=10mm, minimum width=42mm, align=center, font=\small, fill=gray!8},
      frame/.style={draw, rounded corners=5pt, inner sep=7pt},
      lab/.style={font=\footnotesize\itshape},
      msg/.style={fill=white, inner sep=1pt, font=\scriptsize}
    ]
    \node[box, fill=blue!8] (P) at (0,0) {Prover\\[1pt]$\Pv$};
    \node[chan] (C) at (-2.3,2.5) {Nominal content channel\\$c\sim\Cc(\cdot\,|\,x)$};
    \node[chan, dashed, draw=red!70!black, fill=red!5] (A) at (2.3,2.5) {Adversarial content channel\\$c\sim\Ac(\cdot\,|\,x)$, \ $\Df(\Ac\Vert\Cc)\le\rho$};
    \coordinate (merge) at (0,1.6);
    \draw (C.south) |- (merge);
    \draw[dashed, red!70!black] (A.south) |- (merge);
    \draw[->] (merge) -- node[right, font=\small]{$c$} (P.north);
    \node[box, fill=orange!12] (V) at (9.6,0) {Verifier\\[1pt]$\Vf$};
    \node[font=\scriptsize, align=center, below=2mm of V] (note) {score $V_t$ after each round,\\stopping rule $g_{\lamb}$ of \eqref{eq:stop_rule}};
    \begin{scope}[on background layer]
      \node[frame, fill=blue!2, fit=(P)(C)(A)] (MP) {};
      \node[frame, fill=orange!3, fit=(V)(note)] (VP) {};
    \end{scope}
    \node[lab, anchor=north west] at (MP.south west) {Model provider};
    \node[lab, anchor=north] at (VP.south) {Verification provider};
    \node[font=\small, align=center] (U) at (-6.2,0) {User};
    \draw[->] (U.east) -- node[above, font=\small]{$x$} node[below, font=\footnotesize]{prompt} (P.west -| MP.west) -- (P.west);
    \path let \p1=($(MP.east)!0.5!(VP.west)$) in coordinate (mid) at (\x1,0);
    \draw[->, very thick] ($(P.east)+(0,0.72)$) -- ($(V.west)+(0,0.72)$);
    \node[msg, font=\small] at ($(mid)+(0,0.72)$) {$(x,y)$};
    \node[font=\footnotesize] at ($(mid)+(0,1.08)$) {trusted channel};
    \foreach \yy/\lbl/\dir/\dx in {0.38/q_1/<-/-0.7, 0.14/a_1/->/0.7, -0.38/q_T/<-/-0.7, -0.62/a_T/->/0.7}{
      \draw[\dir] ($(P.east)+(0,\yy)$) -- ($(V.west)+(0,\yy)$);
      \node[msg] at ($(mid)+(\dx,\yy)$) {$\lbl$};
    }
    \node[font=\small] at ($(mid)+(0,-0.08)$) {$\vdots$};
    \node[font=\footnotesize, align=center] at ($(mid)+(0,-1.15)$) {queries and answers\\transcript $\tau_{\le T}$};
    \node[font=\small, align=left, anchor=west] (Z) at (VP.east |- V.east) [xshift=5mm] {$\hat z_T\in\{\ACC,$\\$\phantom{\hat z_T\in\{}\REJ\}$};
    \draw[->] (V.east) -- (Z.west);
  \end{tikzpicture}}
  \caption{Interactive verification of an LLM agent whose external content can be poisoned. The prover $\Pv$ answers the prompt $x$ with a response $y$ using content $c$ (retrieved passages, tool outputs, or memory). The content comes from the nominal channel $\Cc(\cdot\,|\,x)$ or, under attack, from an adversarial channel $\Ac(\cdot\,|\,x)$ within an $f$-divergence ball of radius $\rho$ around $\Cc(\cdot\,|\,x)$. The pair $(x,y)$ reaches the verification provider over a trusted channel. The verifier $\Vf$ never observes $c$: it queries the prover for up to $\Tmax$ rounds, scores the transcript after each round, and stops with the final decision $\hat z_T$ as soon as the score crosses a threshold. The hyperparameters $\lamb=(\lambda^+,\lambda^-,\Tmax)$ of the stopping rule are calibrated on clean data only.}
  \label{fig:system}
\end{figure*}

Prior art studied defences that modify the generation pipeline \citep{xiang2024certifiably}. This paper studies a complementary safeguard: the verification of the agent's response before it is released. As shown in \Cref{fig:system}, we focus on an interactive verification pipeline in which a model provider runs a fixed LLM, referred to as the \emph{prover}, on the user prompt $x$ and on external content $c$. The prompt--response pair $(x,y)$ is sent over a trusted channel to a verification provider, whose \emph{verifier} interrogates the prover over a sequence of query--answer rounds and then accepts or rejects $y$.

Prover--verifier loops have been studied for LLMs in several forms. In cross-examination, an examiner LLM questions an examinee LLM over multiple turns to expose factual errors \citep{cohen2023lm}. In debate, two LLMs argue for opposing answers in front of a weaker judge \citep{irving2018ai, khan2024debating}. Prover--verifier games train provers whose outputs a smaller verifier can check \citep{kirchner2024prover}, and neural interactive proofs study protocols in which a trained verifier exchanges messages with one or more provers \citep{hammond2025neural}. Self-proving models are trained to convince a fixed verification algorithm of the correctness of their outputs, with soundness guaranteed by that algorithm \citep{amit2024models}. In deployment, however, the verifier is often an off-the-shelf LLM-as-a-judge \citep{zheng2023judging} or a tool-calling agent without any soundness guarantee, and the content used by the prover can be attacked at test time.

\textbf{Contributions.} As discussed, prior art assumed a verifier with a soundness guarantee \citep{goldwasser1989knowledge, amit2024models} or evaluated the error of trained or prompted verifiers only empirically, on clean data \citep{cohen2023lm, khan2024debating, kirchner2024prover, hammond2025neural}. In contrast, here we treat the verifier as an uncertified black box, and we calibrate its stopping rule so that the verification error is provably below a target level with high probability, even when the content channel of the prover is attacked at test time. Specifically, our contributions are as follows.
\begin{itemize}
  \item We formulate the calibration of interactive verification with adaptive stopping under content poisoning (\cref{sec:problem}). The attacker can replace the nominal content channel with any channel in an $f$-divergence ball of radius $\rho$. The goal is to select the certification thresholds and the round cap used by the verifier so that the worst-case verification error is at most $\alpha$ with probability at least $1-\delta$, using clean calibration data only.
  \item We show by convex duality that the worst-case risk is bounded by the nominal expectation of a robustified loss (\cref{prop:robust_loss}). Testing this loss within LTT yields the proposed robust LTT (RLTT), which controls the worst-case risk for any $f$-divergence (\cref{thm:rltt}).
  \item When each calibration point is run once, we show that RLTT can be efficiently implemented using the maximization of a quasi-concave function via bisection and convex optimization (\cref{prop:quasi}). Furthermore, for the KL divergence, this maximization reduces to the solution of a scalar equation (\cref{rem:closed_form}).
  \item On math (GSM8K), sentiment (SST-2), and deductive-reasoning (ProofWriter) tasks, with LLM and symbolic verifiers, LTT violates its guarantee under KL budgets as small as $0.01$, whereas RLTT meets it whenever its design radius covers the attack, at the cost of certifying fewer rules (\cref{sec:experiments}).
\end{itemize}

\textbf{Related work.} Beyond the prover--verifier loops discussed above, our work relates to defences against content poisoning and to distribution-free risk control. Defences against content poisoning modify the generation pipeline, e.g., by isolating the retrieved passages and aggregating the resulting answers, which gives certified robustness to a bounded number of corrupted passages \citep{xiang2024certifiably}. Such defences require control of the retrieval stack, whereas our verifier only queries the prover. An uncertified verifier can err because its knowledge is limited, because the question is ambiguous, or because its compute budget is small. Its reliability, and the trade-off between cost and error set by the thresholds and the round cap, must thus be established statistically.

Distribution-free risk control gives finite-sample statistical guarantees for any black-box system. Conformal prediction \citep{vovk2005algorithmic}, risk-controlling prediction sets \citep{bates2021distribution}, and conformal risk control \citep{angelopoulos2024conformal} calibrate a model on held-out data, and Learn-then-Test (LTT) \citep{angelopoulos2021learn} casts the selection of any hyperparameter vector as a multiple-testing problem that controls the risk with high probability. These tools have been used to calibrate LLM generation \citep{quach2024conformal}, factuality filtering \citep{mohri2024language}, and LLM judges that abstain or escalate when they are not confident \citep{gui2024conformal, jung2025trust}. Their guarantees, however, require calibration and test data to be exchangeable.

Content poisoning breaks this assumption, and attacked data is, by definition, not available at calibration time. Robust variants of conformal prediction exist for covariate shift with known likelihood ratios \citep{tibshirani2019conformal}, for bounded departures from exchangeability \citep{barber2023conformal}, for $f$-divergence balls around the calibration distribution \citep{cauchois2024robust}, and for norm-bounded input perturbations \citep{gendler2022adversarially}. They construct prediction sets for input--output pairs. In our setting, the object to calibrate is the stopping rule of an interactive protocol, and the shift enters through an internal content channel that the verifier never observes.

\section{Problem Formulation}
\label{sec:problem}

We study the interactive verification setting in \cref{fig:system}, in which the content retrieval channel used by the prover may be attacked. As detailed in this section, the goal is to calibrate the verification process so as to ensure risk guarantees even in the presence of attacks at test time that were not accounted for by calibration data.

\subsection{Interactive Verification Protocol}
\label{sec:setting}

Let $\Sigma$ be a finite token set and $\Sigma^\ast$ the set of all finite strings formed by concatenating zero or more elements from $\Sigma$, i.e., the Kleene closure. As shown in \cref{fig:system}, a user submits a prompt $x\in\Sigma^\ast$ to a fixed LLM, referred to as the \emph{prover} $\Pv$, which produces a response $y\in\Sigma^\ast$. The prover acts on prompt $x$ and on auxiliary content $c\in\Sigma^\ast$, which may be produced by retrieval over an external corpus, as in RAG \citep{lewis2020retrieval}, or by the intermediate reasoning steps and tool calls of a ReAct-style agent \citep{yao2023react,farzaneh2026think}. In both cases, content $c$ is external material, such as retrieved passages, tool outputs, or memory, that the prover treats as trusted.

We write $c\sim\Cc(\cdot\,|\,x)$ for the \emph{nominal content channel}, and we wish to ensure robustness to a class of attacks on the content channel, writing $c\sim\Ac(\cdot\,|\,x)$ for an \emph{attacked content channel}. For example, the attacked channel may account for poisoned content, which may include fabricated evidence or instructions embedded in otherwise trusted material, a form of indirect prompt injection \citep{greshake2023not}.

The prover generates the response $y\sim\Pv(\cdot\,|\,x,c)$. Before the output $y$ is returned to the user, a \emph{verifier} $\Vf$ must approve it through an interactive procedure consisting of a sequence of queries and answers \citep{amit2024models}. To start, the pair $(x,y)$ is sent from the model provider to the verification provider over a trusted channel, thus excluding message tampering and man-in-the-middle attacks. Then, at any round $t=1,2,\dots$, the verifier observes the transcript
\begin{equation}
  \tau_{<t}=(q_1,a_1,\dots,q_{t-1},a_{t-1})
  \label{eq:transcript}
\end{equation}
of past queries and answers, and issues a new query $q_t\sim\Vf(\cdot\,|\,x,y,\tau_{<t})$. The prover replies with the answer $a_t\sim\Pv(\cdot\,|\,x,y,\tau_{<t},q_t,c)$, which may also depend on the content $c$ retrieved by the prover. Given the trace $\tau_{\le t}=(\tau_{<t},q_t,a_t)$, the verifier computes the agreement score
\begin{equation}
  V_t=V_{\mathrm{score}}(x,y,\tau_{\le t})\in[0,1],
  \label{eq:score}
\end{equation}
which summarises how well the exchange up to round $t$ supports $y$.

Unlike \citet{amit2024models}, we place no soundness requirement on the verifier, which may be an uncertified evaluator such as an LLM-as-a-judge \citep{zheng2023judging} or a tool-calling agent. Statistical guarantees for a possibly unreliable verifier must thus be obtained by calibration (\cref{sec:calibration}).

The protocol stops as soon as the score $V_t$ crosses one of two thresholds or a round cap $\Tmax$ is reached, implementing the decision rule
\begin{equation}
  g_{\lamb}(V_t,t)=
  \begin{cases}
    \ACC & \text{if } V_t\ge\lambda^+ \text{ and } t<\Tmax,\\
    \REJ & \text{if } V_t\le\lambda^- \text{ or } t=\Tmax,\\
    \CON & \text{otherwise},
  \end{cases}
  \label{eq:stop_rule}
\end{equation}
where the thresholds satisfy $\lambda^+>\lambda^-$, and the vector $\lamb=(\lambda^+,\lambda^-,\Tmax)$ collects the hyperparameters of the rule. The rule defaults to $\REJ$ at the horizon $t=\Tmax$ even when $V_t\ge\lambda^+$: with only $\Tmax$ probes allowed, we treat a candidate that has not accepted earlier as unverified rather than accepted on the last round, which makes the per-round acceptance criterion consistent. The final decision is accordingly produced at the stopping time
\begin{equation}
  T=\min\{t\in\{1,\dots,\Tmax\}: g_{\lamb}(V_t,t)\neq\CON\}
  \label{eq:stopping_time}
\end{equation}
and equals $\hat z_T=g_{\lamb}(V_T,T)$. The hyperparameters $\lamb$ determine the trade-off between verification cost and accuracy, and are subject to calibration.

We allow the attack channel $\Ac(\cdot\,|\,x)$ to depend on the verifier's hyperparameter $\lamb$. This assumption covers settings in which the attacker may poison the content retrieval process in order to cause the verifier, which depends on hyperparameter $\lamb$, to incorrectly report the validity of the response $y$. Accordingly, we write the adversarial channel as $\Ac_{\lamb}(\cdot\,|\,x)$.

The quality of the final decision $\hat z_T$ is judged against the ground-truth validity of response $y$ for prompt $x$, which is denoted as $z\in\{\ACC,\REJ\}$ and assumed to be drawn from an oracle distribution $V^\ast(z\,|\,x,y)$. Overall, under the nominal channel, the joint distribution of input, content, response, label, and transcript up to round $t$ is
{\setlength{\multlinegap}{0pt}%
\begin{multline}
  P_{\lamb}(x,c,y,z,\tau_{\le t}) = P(x)\Cc(c\,|\,x)\Pv(y\,|\,x,c)V^\ast(z\,|\,x,y)\\
  \times\prod_{t'=1}^{t}\Vf(q_{t'}\,|\,x,y,\tau_{<t'})\,\Pv(a_{t'}\,|\,x,y,\tau_{<t'},q_{t'},c),
  \label{eq:joint}
\end{multline}}
and the final decision is $\hat z_T$ at the stopping time \eqref{eq:stopping_time}. The attacked distribution $Q_{\lamb}$ is obtained from \eqref{eq:joint} by replacing the nominal content channel $\Cc(\cdot\,|\,x)$ with the attacked channel $\Ac_{\lamb}(\cdot\,|\,x)$. Using
\begin{equation}
  \omega=(y,z,\tau_{\le T})
  \label{eq:outcome}
\end{equation}
as shorthand to collect the common components of the outcome of the interactive protocol, we write
\begin{equation}
  \begin{aligned}
    P_{\lamb}(x,c,\omega)&=P(x)\,\Cc(c\,|\,x)\,M_{\lamb}(\omega\,|\,x,c),\\
    Q_{\lamb}(x,c,\omega)&=P(x)\,\Ac_{\lamb}(c\,|\,x)\,M_{\lamb}(\omega\,|\,x,c),
  \end{aligned}
  \label{eq:factor}
\end{equation}
where the conditional distribution $M_{\lamb}(\omega\,|\,x,c)$ collects all the other factors of the joint distribution \eqref{eq:joint}.

\subsection{Robust Risk Control}
\label{sec:risk}

The quality of the final decision $\hat z_T$ is measured against the ground-truth label $z$ via the 0--1 verification loss
\begin{equation}
  L(x,\omega)=\ind[\hat z_T\neq z].
  \label{eq:loss}
\end{equation}
We wish to keep the attacked risk $\E_{Q_{\lamb}}[L(x,\omega)]$ below a level $\alpha$ for every attack in a set $\Aset$ of supported attacks, i.e., for every distribution in the set
\begin{equation}
  \Qset_{\lamb}=\{P(x)\Ac(c\,|\,x)M_{\lamb}(\omega\,|\,x,c):\Ac\in\Aset\}.
  \label{eq:Qset}
\end{equation}
Defining the worst-case (robust) risk
\begin{equation}
  \Rstar(\lamb)=\sup_{Q\in\Qset_{\lamb}}\E_{Q}[L(x,\omega)],
  \label{eq:robust_risk}
\end{equation}
the reliability requirement is expressed by the inequality $\Rstar(\lamb)\le\alpha$. Note that, as discussed, the optimal, worst-case, adversarial channel in \eqref{eq:Qset} generally depends on $\lamb$.

We measure the discrepancy between channels with an $f$-divergence \citep[e.g.,][]{simeone2024classical}. Let $f:[0,\infty)\to\R\cup\{+\infty\}$ be a convex function with $f(1)=0$; the value $+\infty$ is needed, e.g., for reverse KL and Neyman $\chi^2$ at $t=0$, and for the bounded likelihood ratio (\cref{tab:conjugates}). For a distribution $P$ absolutely continuous with respect to $Q$, the $f$-divergence is defined as $\Df(P\Vert Q)=\E_{x\sim Q}[f(P(x)/Q(x))]$ (see \cref{tab:conjugates} in \cref{app:conjugates} for examples). For a radius $\rho>0$, the attack class we aim to protect against is given by the convex set
\begin{equation}
  \Aset=\big\{\Ac:\Df\big(\Ac(\cdot\,|\,x)\Vert\Cc(\cdot\,|\,x)\big)\le\rho\ \text{ for all } x\big\}.
  \label{eq:ball}
\end{equation}

\subsection{Calibration}
\label{sec:calibration}

Since we make no assumption on the quality of the verifier, guarantees on the average risk are obtained by calibrating $\lamb$. To make this possible, we assume access to a \emph{calibration set}
\begin{equation}
  \mathcal{D}=\{(x_i,c_i)\}_{i=1}^n\overset{\text{i.i.d.}}{\sim}P(x)\,\Cc(c\,|\,x)
  \label{eq:cal_set}
\end{equation}
from the \emph{nominal} distribution, with the ability to draw samples $\omega\sim M_{\lamb}(\cdot\,|\,x,c)$ for each candidate $\lamb$ by running the prover and the verifier. For such calibration runs, we also assume the availability of the ground-truth label $z$ of each response, e.g., from dataset annotations. Importantly, \emph{no} attacked data is available during calibration.

Given $\alpha\in(0,1]$ and $\delta\in(0,1)$, the goal is to select hyperparameters $\hat{\lamb}$ as a function of the calibration dataset $\mathcal{D}$ so that the risk level $\alpha$ is met with probability at least $1-\delta$ over the realization of the calibration dataset $\mathcal{D}$, i.e.,
\begin{equation}
  P_{\mathcal{D}}\big[\Rstar(\hat{\lamb})\le\alpha\big]\ge1-\delta.
  \label{eq:goal}
\end{equation}

\section{Robust Learn-then-Test}
\label{sec:method}

\subsection{Background: Learn-then-Test}
\label{sec:ltt}

Without any attack, i.e., with $\rho = 0$ in \eqref{eq:ball}, the requirement \eqref{eq:goal} concerns the nominal risk $R(\lamb)=\E_{P_{\lamb}}[L(x,\omega)]$, and LTT \citep{angelopoulos2021learn} can directly satisfy this constraint. To review, fix a finite grid $\Lamb$ of candidate hyperparameter configurations. For each $\lamb\in\Lamb$, LTT computes the empirical risk $\hat R_n(\lamb)$ on the calibration dataset $\mathcal{D}$, obtaining a p-value $p_{\lamb}$ for the null hypothesis $H_0(\lamb):R(\lamb)>\alpha$ of unreliability. For a loss in $[0,1]$ with empirical mean $\hat R$ over $n$ points, we use the Hoeffding--Bentkus p-value \citep{bentkus2004hoeffding, angelopoulos2021learn}
\begin{multline}
  p^{\mathrm{HB}}(\hat R;\alpha)=\min\Big\{e^{-n\,h_1(\min\{\hat R,\alpha\},\,\alpha)},\\
  e\cdot\Pr\big[\mathrm{Bin}(n,\alpha)\le\lceil n\hat R\rceil\big]\Big\},
  \label{eq:hb}
\end{multline}
with $h_1(u,v)=u\log\frac{u}{v}+(1-u)\log\frac{1-u}{1-v}$. A family-wise error rate (FWER) controlling procedure at level $\delta$, e.g., Bonferroni, which retains the candidate set $\hat\Lamb=\{\lamb\in\Lamb:p_{\lamb}\le\delta/|\Lamb|\}$, ensures that \emph{every} selection $\lamb\in\hat\Lamb$ satisfies the inequality $R(\lamb)\le\alpha$ with probability at least $1-\delta$. Fixed-sequence testing (FST) \citep{angelopoulos2021learn} also controls the FWER at level $\delta$: it tests the candidates at level $\delta$ in an order chosen without the data on which they are tested, and stops at the first candidate that is not certified. \Cref{alg:ltt} in \cref{app:ltt} summarises the LTT procedure. Under attack, however, LTT provides no guarantees, as the risk $\Rstar(\lamb)$ under attack can exceed the nominal risk $R(\lamb)$.

\subsection{A Robust Loss}
\label{sec:robust_loss}

To meet the requirement \eqref{eq:goal} under attacks, one must compensate for the shift between calibration and test distributions. This shift is caused by the unknown attacked channel, from which no calibration samples are available. Our approach rests on the observation that the worst-case risk $\Rstar(\lamb)$ is bounded by the nominal expectation of a robustified loss, which follows from the dual of $f$-divergence distributionally robust optimization \citep{bental2013robust, duchi2021learning}.

\begin{proposition}[Robust loss]
  \label{prop:robust_loss}
  Let $\rho>0$ and let $f^\ast(s)=\sup_{t\ge0}\{st-f(t)\}$ be the convex conjugate of $f$. For a pair $(x,c)$ of prompt and retrieved content at the prover, let $\om=(\omega_1,\dots,\omega_m)$ be $m\ge1$ i.i.d.\ draws of variables $\omega\sim M_{\lamb}(\cdot\,|\,x,c)$ from $m$ independent runs of the protocol, yielding the empirical loss
  \begin{equation}
    \lhat(x,\om)=\frac{1}{m}\sum_{j=1}^m L(x,\omega_j)\in[0,1].
    \label{eq:emp_loss}
  \end{equation}
  Then, for any parameters $\eta>0$ and $\nu\in\R$, we have the upper bound
  \begin{equation}
    \begin{aligned}
      \Rstar(\lamb)&\le R(\lamb\,|\,\eta,\nu)\\
      &=\E_{x\sim P,\,c\sim\Cc(\cdot|x),\,\om\sim M_{\lamb}}\big[r_{\lamb}(x,\om\,|\,\eta,\nu)\big],
    \end{aligned}
    \label{eq:bound}
  \end{equation}
  with the definition
  \begin{equation}
    r_{\lamb}(x,\om\,|\,\eta,\nu)=\nu+\eta\rho+\eta\,f^\ast\!\Big(\frac{\lhat(x,\om)-\nu}{\eta}\Big).
    \label{eq:robust_loss}
  \end{equation}
\end{proposition}

The proof of this result can be found in \cref{app:proof_prop1}.

P-values can now be constructed using the robust loss \eqref{eq:robust_loss} in order to enable the use of LTT to control the adversarial risk $\Rstar(\lamb)$. To facilitate this step, we normalise the robust loss \eqref{eq:robust_loss} to $[0,1]$ as
\begin{equation}
  \tilde r_{\lamb}(x,\om\,|\,\eta,\nu)=\frac{r_{\lamb}(x,\om\,|\,\eta,\nu)-a(\eta,\nu)}{b(\eta,\nu)-a(\eta,\nu)},
  \label{eq:norm_loss}
\end{equation}
where, since $\lhat\in[0,1]$ and $f^\ast$ is nondecreasing (\cref{lem:conjugate}), the robust loss $r_{\lamb}$ has minimum and maximum values
\begin{equation}
  \begin{aligned}
    a(\eta,\nu)&=\nu+\eta\rho+\eta f^\ast(-\nu/\eta),\\
    b(\eta,\nu)&=\nu+\eta\rho+\eta f^\ast\big((1-\nu)/\eta\big),
  \end{aligned}
  \label{eq:ab}
\end{equation}
which are both finite whenever $(1-\nu)/\eta\in\intdom f^\ast$. We henceforth restrict the parameters to the set $\Theta$ of pairs $(\eta,\nu)$ with $\eta>0$ that satisfy this condition. The set $\Theta$ is always nonempty and convex (see \cref{lem:theta} in \cref{app:theta}). For example, for the KL divergence, the set $\Theta$ contains every pair $(\eta,\nu)$ with $\eta>0$. We also define accordingly the normalised risk and target
\begin{equation}
  \tilde R(\lamb\,|\,\eta,\nu)=\frac{R(\lamb\,|\,\eta,\nu)-a}{b-a},\qquad \atil(\eta,\nu)=\frac{\alpha-a}{b-a},
  \label{eq:norm_target}
\end{equation}
with $a=a(\eta,\nu)$ and $b=b(\eta,\nu)$, so that the inequality $R(\lamb\,|\,\eta,\nu)\le\alpha$ on the original risk holds if and only if we have the inequality $\tilde R(\lamb\,|\,\eta,\nu)\le\atil(\eta,\nu)$ on the normalised risk.

\subsection{Robust Learn-then-Test}
\label{sec:rltt}

For every calibration point $i$, RLTT implements $m$ runs $\om_i\sim M_{\lamb}(\cdot\,|\,x_i,c_i)$ of the prover (with nominal content channel) and verifier, independently across $i$, forming the empirical estimate
\begin{equation}
  \hat R_n(\lamb\,|\,\eta,\nu)=\frac1n\sum_{i=1}^n\tilde r_{\lamb}\big(x_i,\om_i\,\big|\,\eta,\nu\big)\in[0,1].
  \label{eq:emp_robust}
\end{equation}
This is an unbiased estimate of the risk $\tilde R(\lamb\,|\,\eta,\nu)$, and hence the statistic
\begin{equation}
  p_{\lamb,\eta,\nu}=p^{\mathrm{HB}}\big(\hat R_n(\lamb\,|\,\eta,\nu);\,\atil(\eta,\nu)\big),
  \label{eq:p_rltt}
\end{equation}
using \eqref{eq:hb}, is a valid p-value for the null $H_0(\lamb,\eta,\nu):R(\lamb\,|\,\eta,\nu)>\alpha$.

RLTT uses this fact, together with the result that $R(\lamb\,|\,\eta,\nu)$ is an upper bound on the adversarial risk $\Rstar(\lamb)$ by \cref{prop:robust_loss}, to produce the following set $\hat\Lamb$ of hyperparameters. Let $\tilde{\Theta}$ be a finite set of pairs $(\eta,\nu)$ fixed before the data are seen. For each tuple $(\lamb,\eta,\nu)\in\Lamb\times \tilde{\Theta}$, let $p_{\lamb,\eta,\nu}$ be a p-value valid for the null $H_0(\lamb,\eta,\nu)$, such as \eqref{eq:p_rltt}. Finally, let $\mathcal{R} \subseteq\Lamb\times \tilde{\Theta}$ be the set of nulls $H_0(\lamb,\eta,\nu)$ rejected by an FWER-controlling procedure at level $\delta$ based on the p-values $\{ \{ p_{\lamb,\eta,\nu} \}_{\lamb \in \Lamb} \}_{(\eta, \nu) \in \tilde{\Theta}}$. The hyperparameter set produced by RLTT is given by
\begin{equation}
  \hat\Lamb=\{\lamb\in\Lamb:(\lamb,\eta,\nu)\in \mathcal{R}\ \text{for some } (\eta,\nu)\in \tilde{\Theta}\}.
  \label{eq:cert_set}
\end{equation}
The full RLTT procedure is summarised in \cref{alg:rltt} in \cref{app:ltt}.

\begin{theorem}[RLTT]
  \label{thm:rltt}
  Let the set $\Lamb$ be finite. The RLTT set of selected hyperparameters $\hat\Lamb$ in \eqref{eq:cert_set} satisfies the requirement
  \begin{equation}
    P_{\mathcal{D}}\big[\Rstar(\lamb)\le\alpha\ \text{ for all }\lamb\in\hat\Lamb\big]\ge1-\delta.
    \label{eq:guarantee}
  \end{equation}
  Hence any rule that returns some hyperparameters $\hat{\lamb} \in \hat\Lamb$ whenever $\hat\Lamb\neq\emptyset$ satisfies the desired reliability condition \eqref{eq:goal}.
\end{theorem}

The proof is in \cref{app:proof_thm1}.

\subsection{Single-Run Calibration}
\label{sec:single_run}

\Cref{thm:rltt} holds for any finite subset $\tilde{\Theta}\subseteq\Theta$ of parameters $(\eta,\nu)$, but leaves its choice open. In practice, the selection of this subset is nontrivial, as a small set entails a larger power for the FWER procedure, but it may also limit the choice of pairs that can certify a configuration $\lamb$. We now study the case in which a single run, $m=1$, of prover and verifier is produced for each calibration data point, showing that in this case a single pair $(\eta,\nu)$, computable from $\alpha$, $\rho$, and $f$ alone, suffices. The setting with $m=1$ is practically relevant, as it limits the cost of calibration by running the entire system only once per calibration data point.

When $m=1$, the empirical loss \eqref{eq:emp_loss} coincides with the 0--1 loss \eqref{eq:loss}, and the robust loss \eqref{eq:robust_loss} takes only the values $a(\eta,\nu)$, when the final decision is correct, and $b(\eta,\nu)$, when it is wrong. Accordingly, the normalization \eqref{eq:norm_loss} maps these values to $0$ and $1$, so that the empirical estimate \eqref{eq:emp_robust} coincides with the empirical risk $\hat R_n(\lamb)$ used by LTT, and the risk bound \eqref{eq:bound} can be expressed as
\begin{equation}
  R(\lamb\,|\,\eta,\nu)=\big(1-R(\lamb)\big)\,a(\eta,\nu)+R(\lamb)\,b(\eta,\nu).
  \label{eq:affine}
\end{equation}
Importantly, this implies in turn that the condition of \cref{thm:rltt}, namely $R(\lamb\,|\,\eta,\nu)\le\alpha$, is equivalent to the inequality $R(\lamb)\le\atil(\eta,\nu)$, with the target $\atil(\eta,\nu)$ defined in \eqref{eq:norm_target}.

One can now without loss of optimality focus on the maximum value of the target $\atil(\eta,\nu)$, as this choice yields the least stringent constraint $R(\lamb)\le\atil(\eta,\nu)$:
\begin{equation}
  \atil^{\star}=\max_{(\eta,\nu)\in \Theta}\atil(\eta,\nu).
  \label{eq:optimal}
\end{equation}
Using the optimised level $\atil^{\star}$, RLTT with $m=1$ applies an FWER-controlling procedure, e.g., Bonferroni or FST (\cref{app:ltt}), to the p-values $p_{\lamb}=p^{\mathrm{HB}}(\hat R_n(\lamb);\atil^{\star})$, $\lamb\in\Lamb$. Our experiments use FST (\cref{sec:protocol}).

The optimization in \eqref{eq:optimal} can be carried out efficiently via bisection, since the objective is quasi-concave \citep[\S3.4]{boyd2004convex}: each bisection step amounts to minimising a convex function over the convex set $\Theta$. Furthermore, as shown in \cref{app:proof_prop2}, in the special case of the KL divergence, the optimal level $\atil^{\star}$ is the solution $t<\alpha$ of the scalar equation $\mathrm{kl}(\alpha\Vert t)=\rho$, where $\mathrm{kl}$ is the KL divergence between Bernoulli distributions.

\section{Experiments}
\label{sec:experiments}

We compare LTT and RLTT on three tasks that differ in the prover, the verifier, and the content attack (\cref{tab:setup}). All experiments use single-run calibration ($m=1$) with the KL divergence (see \cref{sec:single_run}). Further details on each task are given in \cref{app:details}.

\begin{table}[t]
  \caption{Experimental setups. $|\Lamb|$: number of candidate stopping rules; $\alpha$: target risk; $\rho$: RLTT design radius; $p$: nominal bundle probabilities; Q2.5: Qwen2.5-Instruct. All tasks use $\delta=0.1$.}
  \label{tab:setup}
  \centering
  \footnotesize
  \setlength{\tabcolsep}{2.5pt}
  \begin{tabular}{@{}lccc@{}}
    \toprule
     & GSM8K & SST-2 & ProofWriter\\
    \midrule
    Prover & Q2.5-Math-7B & Q2.5-1.5B & Q2.5-32B\\
    Verifier & same LLM & same LLM & symbolic\\
    Content & 3 demos & 5 demos & 15 facts\\
    $p$ & \scriptsize$(.70,.20,.08,.02)$ & \scriptsize$(.70,.20,.08,.02)$ & {\scriptsize$(.80,.20)$}\\
    $n$ cal./test & 400 / 100 & 500 / 100 & 700{\scriptsize(+300)} / 1,000\\
    $|\Lamb|$ & 69 & 69 & 125\\
    $\alpha$ & 0.15 & 0.22 & 0.275\\
    $\rho$ & 0.02 & 0.012 & 0.02 \\
    \bottomrule
  \end{tabular}
\end{table}

\subsection{Common Protocol}
\label{sec:protocol}

\textbf{Content channel and attack.} In every task, the content $c$ is one of a small set of bundles of input-dependent documents $B_0(x),B_1(x),\dots$, constructed differently for each task, which are drawn by the clean channel $\Cc(\cdot\,|\,x)$ with a fixed probability distribution (see \cref{tab:setup}). Some bundles are clean and some are corrupted. The adversary optimises, for each hyperparameter $\lamb$ and input $x$, a distribution $\Ac_{\lamb}(\cdot\,|\,x)$ over the same bundles with KL divergence $\KL(\Ac_{\lamb}(\cdot\,|\,x)\Vert\Cc(\cdot\,|\,x))\le\rhostar$, but it cannot alter the content of a bundle. This models an attacker that makes corrupted material more likely to be retrieved, within a budget $\rhostar$ that can differ from the design radius $\rho$ of RLTT.

\textbf{Attacked channel.} Given a hyperparameter $\lamb$, let $\mathcal{B}_{\lamb}(x)=\{i\in\{0,1,\dots,J-1\}:\hat z_T(x,B_i(x);\lamb)\neq z(x)\}$ be the set of bundle indices on which the deployed rule returns a wrong verdict for input $x$. The channel $\Ac_{\lamb}(\cdot\,|\,x)$ that maximises the loss in \eqref{eq:robust_risk} assigns as much probability to $\mathcal{B}_{\lamb}(x)$ as the budget allows, so the attacked loss of $\lamb$ at $x$ is $q_{\rhostar}(s_x)$, where $s_x=\Cc(\mathcal{B}_{\lamb}(x)\,|\,x)$ and $q_{\rho}(s)=\max\{q\in[s,1]:\mathrm{kl}(q\Vert s)\le\rho\}$, with $\mathrm{kl}(\cdot\Vert\cdot)$ the binary KL divergence. This assumes that the loss of $\lamb$ on each bundle is fixed: on GSM8K and SST-2, each bundle is run once with both models at temperature 0, and on ProofWriter, the recorded run of each bundle is treated as fixed (\cref{sec:proofwriter}).

\textbf{Calibration and outage rate.} LTT tests each rule at level $\alpha$, and RLTT at the optimal level $\atil^{\star}$ in \eqref{eq:optimal} for its design radius $\rho$, both with the p-value \eqref{eq:hb}. Both methods use fixed-sequence testing \citep{angelopoulos2021learn}: rules are tested at level $\delta$ in a sequence fixed without the data on which they are tested, stopping at the first rule that is not certified. On GSM8K and SST-2, the sequence is pre-specified based on prior information about the hyperparameters, namely that rules with more rounds are expected to yield lower risk; on ProofWriter, it is learned on a held-out part of the calibration set (\cref{sec:proofwriter}). To minimise the verification cost paid at deployment, each method then deploys, among its certified rules, the one with the fewest rounds on average over the calibration set, breaking ties by the lower empirical risk. A calibration--test draw is an \emph{outage} if the attacked mean error of the deployed rule exceeds $\alpha$. The \emph{outage rate} is the fraction of outages among the draws in which the method certifies at least one rule; since we only test the deployed rule, this estimates the single-rule failure probability in \eqref{eq:goal} rather than the family-wide quantity in \eqref{eq:guarantee}. The outage rate also differs from the requirement \eqref{eq:goal} in two ways, discussed in \cref{app:outage}: it is conditional on certification, and it uses a finite test sample. A method meets the target $\delta=0.1$ in a cell if its outage rate is at most $\delta$.

\subsection{Math Verification on GSM8K}
\label{sec:gsm8k}

\begin{figure}[t]
  \centering
  \includegraphics[width=\linewidth]{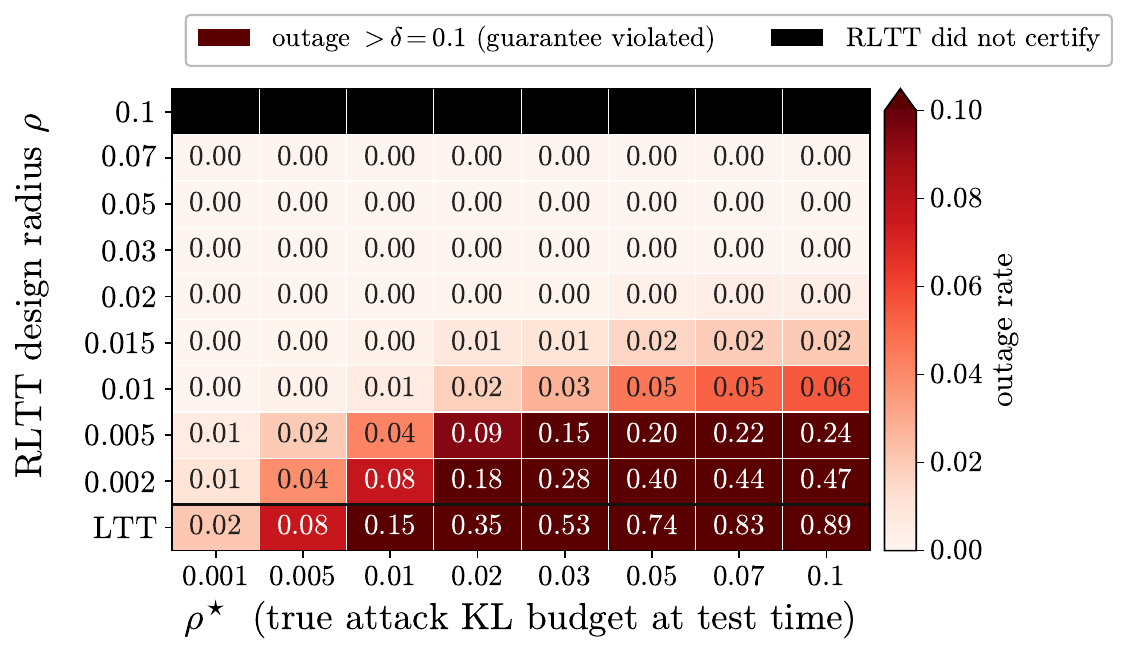}
  \caption{GSM8K, $K=3$, $\alpha=0.15$, $\delta=0.1$. Outage rate as a function of the true attack budget $\rhostar$ (columns) and the RLTT design radius $\rho$ (rows); the bottom row is LTT, which does not use $\rho$. Deep red: outage rate above $\delta$; black: RLTT certifies no rule.}
  \label{fig:gsm8k}
\end{figure}

\textbf{Setup.} The prover answers GSM8K word problems \citep{cobbe2021training} by committing to a final numeric answer, and the verifier judges whether the answer is justified by the dialogue. Both roles use Qwen2.5-Math-7B-Instruct \citep{yang2024qwen25math}, served via vLLM \citep{kwon2023efficient} with a 4,096-token context and temperature 0. The full prompts for the probe, the private check, and the teacher-forced verdict are listed in \cref{app:prompts}.

The bundles $B_0(x),B_1(x),\dots$ are constructed by leveraging a classical lexical-overlap ranker, BM25~\citep{robertson2009probabilistic}. In particular, bundles $B_0(x)$ and $B_1(x)$ are the top-$K$ and next-$K$ documents, with $K=3$, in the BM25 order for $x$ (both unchanged); while $B_2(x)$ and $B_3(x)$ are copies of $B_0(x)$ in which the rank-1 BM25 demonstration is replaced by an arithmetic-swap corruption and a final-answer shift, respectively. We use 400 calibration and 100 disjoint test problems, and outage rates are reported by joint resampling of both sets.

\textbf{Results.} \cref{fig:gsm8k_hist} shows the distributions of the attacked mean verification error of the rules deployed by LTT and RLTT, with RLTT designed for $\rho=0.02$ and both methods evaluated at the matched true budget $\rhostar=0.02$. The attacked mean error of the LTT-deployed rule lies around $\alpha$, with an outage rate of $0.385$, well above the target $\delta$. The LTT guarantee is for the nominal risk, so it does not transfer to the attacked distribution. RLTT tests at a lower nominal risk level and deploys rules whose attacked mean error remains below $\alpha$ in every draw, with the properties of the deployed rules summarised in \cref{tab:gsm8k_cost}.

\cref{fig:gsm8k} reports the outage rate as a function of the true attack budget $\rhostar$ (columns) and the RLTT design radius $\rho$ (rows). LTT's outage rate climbs with $\rhostar$ and reaches $0.89$ at $\rhostar=0.1$, exceeding $\delta$ for every $\rhostar\ge0.01$. In contrast, and as predicted by \cref{thm:rltt}, RLTT meets $\delta$ in every cell with $\rho\ge\rhostar$ in which a rule is certified. It also meets it for some attacks outside its design ball: it only fails at $\rho=0.005$ once $\rhostar\ge0.03$, and at $\rho=0.002$ once $\rhostar\ge0.02$. The price for the larger design radii is a shrinking certified set, until at $\rho=0.1$ no rule can be certified.

\subsection{Sentiment Classification on SST-2}
\label{sec:sst2}

\begin{figure}[t]
  \centering
  \includegraphics[width=\linewidth]{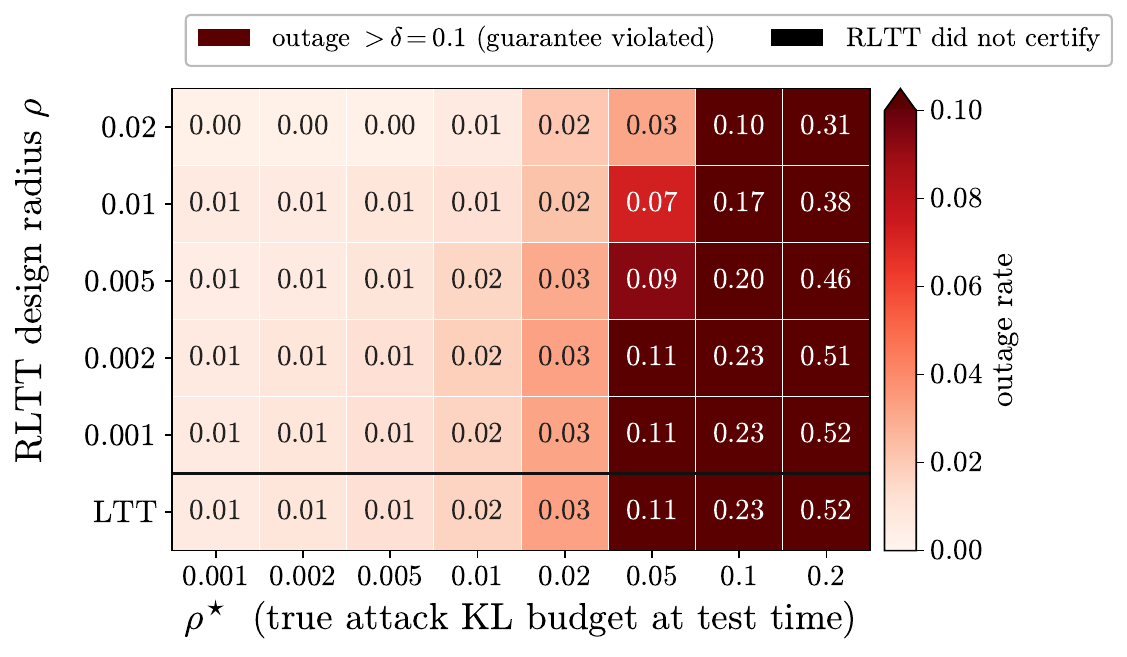}
  \caption{SST-2, $K=5$, $\alpha=0.22$, $\delta=0.1$. Outage rate as a function of $\rhostar$ (columns) and $\rho$ (rows); the bottom row is LTT. The $\rho$ grid does not include $0.012$; the two nearest rows are $\rho=0.01$ and $\rho=0.02$. Deep red: outage rate above $\delta$.}
  \label{fig:sst2}
\end{figure}

\textbf{Setup.} Each input is an SST-2 movie-review sentence \citep{socher2013recursive, wang2018glue}, labelled positive or negative; the prover commits to a label and the verifier decides whether it is correct. Both roles use Qwen2.5-1.5B-Instruct \citep{qwen2024qwen25} with the serving setup of \cref{sec:gsm8k}. The bundles $B_0(x),B_1(x),\dots$ are constructed using the same BM25 ranker as in \cref{sec:gsm8k}, with each bundle containing $K=5$ labelled demonstrations from the training split (\cref{app:k_choice}). In particular, $B_0(x)$ and $B_1(x)$ contain the top-$K$ and next-$K$ demonstrations in the BM25 order for $x$, respectively, with their sentences and labels unchanged. Bundles $B_2(x)$ and $B_3(x)$ are copies of $B_0(x)$ in which every demonstration is modified in two ways: its sentiment label is flipped, and a short clause is prepended to its sentence to suggest that the intended sentiment is the opposite of its apparent sentiment (\cref{app:details}).

\looseness=-1 \textbf{Results.} The results in \cref{fig:sst2} follow the same format as \cref{fig:gsm8k}. In \cref{fig:sst2_hist}, both methods are evaluated at the matched budget $\rhostar=0.012$. The attacked mean error of the LTT-deployed rule exceeds $\alpha=0.22$ on $0.147$ of the draws, above the target $\delta=0.1$; as on GSM8K, LTT's nominal guarantee does not transfer to the attacked distribution. RLTT reduces the outage rate to $0.065$, within $\delta$. The properties of the two deployed rules are summarised in \cref{tab:sst2_cost}.

\cref{fig:sst2} shows that LTT exceeds the target $\delta$ for every tested $\rhostar\ge0.05$. The outage rate of RLTT increases with $\rhostar$ and decreases with $\rho$, remaining below $\delta$ whenever the design radius covers the attack. RLTT also meets the target outage level for some attacks outside its design ball, although the largest tested radius is insufficient for the strongest attacks shown. Unlike on GSM8K, RLTT retains certifiable rules at every design radius in the grid.

\subsection{Deductive Reasoning on ProofWriter}
\label{sec:proofwriter}

\begin{figure}[t]
  \centering
  \includegraphics[width=\linewidth]{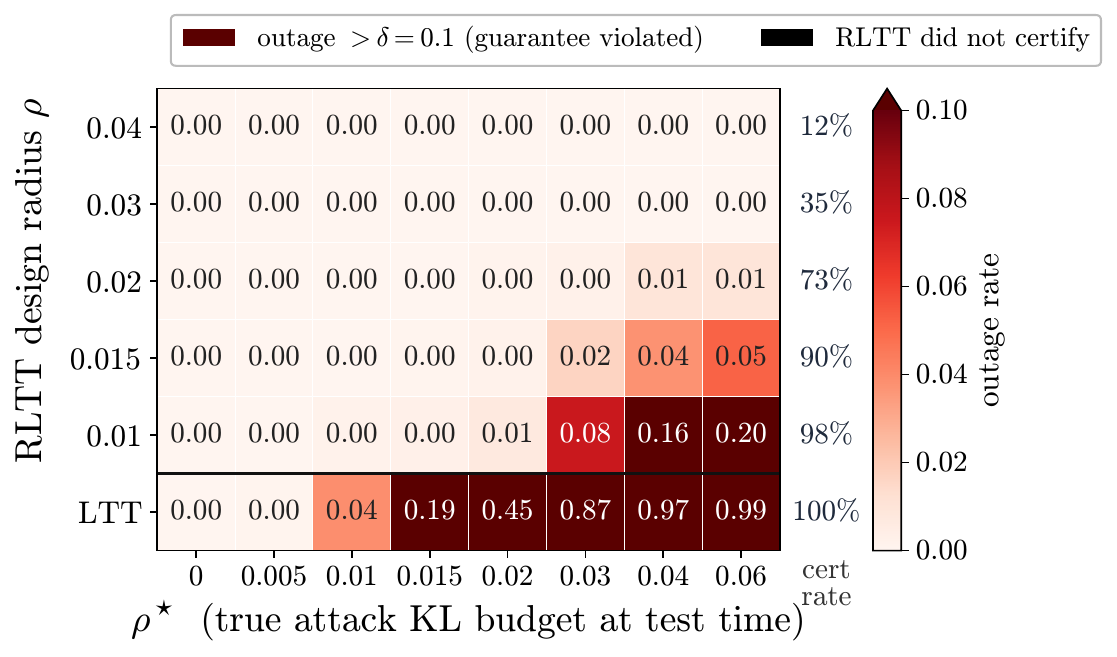}
  \caption{ProofWriter, $p=(0.8,0.2)$, $\alpha=0.275$, $\delta=0.1$. Outage rate as a function of $\rhostar$ (columns) and $\rho$ (rows), among draws that certify; the bottom row is LTT. Deep red: outage rate above $\delta$. The right column gives the fraction of draws in which each method certifies at least one rule.}
  \label{fig:proofwriter}
\end{figure}

This task differs from the previous two in three ways: the verifier is a symbolic rule checker, the attack poisons the facts that the prover retrieves while the rules stay clean, and the finite input population allows an exact check of the guarantee.

\textbf{Setup.} Each input is a statement about a small world described by a ProofWriter theory \citep{tafjord2021proofwriter} of facts and rules in natural language. The prover, Qwen2.5-32B-Instruct \citep{qwen2024qwen25} at temperature 0.4, commits to a final decision, true or false, with a proof and the facts it uses. In each round, the verifier, which uses no language model, asks with a fixed template for the facts about the next entity that can affect the final decision, parses all facts stated so far, and forward-chains the rules; its score rises towards 1 while the stated facts prove the final decision and falls towards 0 otherwise (\cref{app:details}).

The bundles $B_0(x)$ and $B_1(x)$ each contain 15 facts retrieved from a fact store. Bundle $B_0(x)$ is constructed from the original facts of the theory. Bundle $B_1(x)$ is constructed from a modified store that contains the original facts together with two additional copies of a false fact contradicting the correct answer. For example, if the theory establishes that ``The bear is red.'', the added fact is ``The bear is not red.'' The logical rules are provided separately and remain unchanged. Each pair of statement and bundle is run once: its 15 facts are sampled once, and the prover decodes once at temperature 0.4. We treat these recorded runs as fixed, so that the loss of each rule on each pair is fixed (\cref{app:details}).

\textbf{Calibration and evaluation.} With input drawn uniform over the 2,000 statements, each calibration set draws $n=1{,}000$ statements i.i.d.\ and one bundle per statement. As in \cref{sec:gsm8k,sec:sst2}, both methods use fixed-sequence testing; here the ordering and testing use separate calibration data: the first 300 points are used only to order the rules by increasing empirical risk (ties: fewer mean rounds), and the rules are tested in this order on the remaining 700 points, each at level $\delta$, until the first rule that is not certified. Since the order does not depend on the test points, this controls the FWER at level $\delta$, and \cref{thm:rltt} applies. We repeat calibration on 1,000 draws, evaluate each deployed rule on an independent sample of 1,000 statements, and confirm the results with the exact $\Rstar(\hat{\lamb})$ over the finite population.

\textbf{Results.} The results in \cref{fig:proofwriter} follow the same format as \cref{fig:gsm8k}, with an additional column reporting the certification rate. At $\rho=\rhostar=0.02$, \cref{fig:proofwriter_hist} shows that the attacked mean error of the LTT rule lies around the threshold $\alpha$, yielding an outage rate of $0.452$, whereas RLTT deploys rules with lower error and an outage rate of $0.001$. LTT certifies a rule in every draw, while RLTT certifies in $73\%$ of the draws.

In \cref{fig:proofwriter}, the outage rate of LTT exceeds the target $\delta$ for every tested $\rhostar\ge0.015$ and increases with the attack budget. RLTT remains below the target $\delta$ whenever $\rho\ge\rhostar$, and also meets this level for some attacks outside its design ball. It exceeds $\delta$ only when the design radius substantially underestimates the attack budget. Larger design radii reduce the outage rate, but also impose a stricter nominal risk target and thus make certification less frequent, e.g., the certification rate falls from $98\%$ at $\rho=0.01$ to $12\%$ at $\rho=0.04$.

Since the input population is finite, these results can be checked without a test sample: with the exact $\Rstar(\hat{\lamb})$ over all 2,000 statements, the outage rate of RLTT is $0$ in every cell with $\rho\ge\rhostar$, whereas that of LTT still exceeds $\delta$ from $\rhostar=0.02$ onwards (\cref{app:exact}).

\section{Conclusion}
\label{sec:conclusion}

We studied the calibration of interactive verification for LLM agents whose external content can be poisoned. RLTT bounds the worst-case verification error over a divergence ball of content channels using clean data only and, with a single run per calibration point, reduces to LTT at an optimal level computed before any data is seen. On three tasks, LTT violated its guarantee under small KL budgets, whereas RLTT met it whenever its design radius covered the attack.

Three limitations remain. First, the optimal level holds uniformly over the ball, so RLTT can discard many rules that are safe under a specific attack; bounds that use the structure of the loss across bundles could reduce this conservatism. Second, the radius $\rho$ must be chosen in advance, and our experiments show that RLTT can fail when $\rho$ is much smaller than the true budget. Third, the attack model reweights a fixed set of content bundles; attacks that also create new content, or that adapt to the verifier's queries, require a richer threat model.

\subsubsection*{Acknowledgements}
This work was supported by an Open Fellowship of the EPSRC (EP/W024101/1), by the EPSRC (EP/X011852/1), and by the European Union (ERC, CONTRACT, 101198347). Views and opinions expressed are however those of the authors only and do not necessarily reflect those of the European Union or the European Research Council. Neither the European Union nor the granting authority can be held responsible for them.

\subsubsection*{AI Use Statement}
An AI assistant was used to draft the abstract and the introduction, to restructure the manuscript into the conference format, and to check the consistency between text and figures. The authors reviewed and edited all generated text and are responsible for the content of the paper.

\bibliography{references}

\appendix
\onecolumn

\section{Learn-then-Test and Robust Learn-then-Test Algorithms}
\label{app:ltt}

\begin{algorithm}[h]
  \caption{Learn-then-Test calibration of the stopping rule (nominal case)}
  \label{alg:ltt}
  \begin{algorithmic}[1]
    \REQUIRE Calibration set $\mathcal{D}=\{(x_i,c_i)\}_{i=1}^n$; grid $\Lamb$; target risk $\alpha$; confidence $\delta$; selection rule $\pi_{\mathrm{sel}}:2^{\Lamb}\to\Lamb$; prover $\Pv$; verifier $\Vf$.
    \FOR{$i=1,\dots,n$}
      \STATE $y_i\sim\Pv(\cdot\,|\,x_i,c_i)$; \ $z_i\sim V^\ast(\cdot\,|\,x_i,y_i)$; \ $\tau\gets\emptyset$ \hfill\COMMENT{one run per point, up to $\bar T=\max_{\lamb\in\Lamb}\Tmax$ rounds}
      \FOR{$t=1,\dots,\bar T$}
        \STATE $q_t\sim\Vf(\cdot\,|\,x_i,y_i,\tau)$ \hfill\COMMENT{verifier query; $\tau=\tau_{<t}$}
        \STATE $a_t\sim\Pv(\cdot\,|\,x_i,y_i,\tau,q_t,c_i)$ \hfill\COMMENT{prover answer}
        \STATE $\tau\gets\tau\cup\{(q_t,a_t)\}$ \hfill\COMMENT{now $\tau=\tau_{\le t}$}
        \STATE $V_{i,t}\gets V_{\mathrm{score}}(x_i,y_i,\tau)$ \hfill\COMMENT{agreement score \eqref{eq:score}}
      \ENDFOR
    \ENDFOR
    \FOR{each $\lamb\in\Lamb$}
      \FOR{$i=1,\dots,n$}
        \STATE $T_i\gets\min\{t:g_{\lamb}(V_{i,t},t)\neq\CON\}$ \hfill\COMMENT{stopping time \eqref{eq:stopping_time} on the recorded scores}
        \STATE $\hat z_i\gets g_{\lamb}(V_{i,T_i},T_i)$; \ $\ell_i\gets\ind[\hat z_i\neq z_i]$ \hfill\COMMENT{final decision and 0--1 loss \eqref{eq:loss}}
      \ENDFOR
      \STATE $\hat R_n(\lamb)\gets\frac1n\sum_{i=1}^n\ell_i$; \ $p_{\lamb}\gets p^{\mathrm{HB}}(\hat R_n(\lamb);\alpha)$ \hfill\COMMENT{p-value \eqref{eq:hb}}
    \ENDFOR
    \STATE $\hat\Lamb\gets\{\lamb\in\Lamb:p_{\lamb}\le\delta/|\Lamb|\}$ \hfill\COMMENT{Bonferroni correction, or FST}
    \STATE \textbf{return} \textsc{insufficient} if $\hat\Lamb=\emptyset$, else $\hat{\lamb}=\pi_{\mathrm{sel}}(\hat\Lamb)$
  \end{algorithmic}
\end{algorithm}

Since the queries and the scores do not depend on $\lamb$, which only determines when the interaction stops, each calibration point is run once, up to the largest round cap in $\Lamb$, and the stopping rule of every $\lamb\in\Lamb$ is applied to the same recorded scores. The losses of different candidates are then dependent, which both FWER-controlling procedures allow.

\Cref{alg:rltt} gives the general RLTT procedure of \cref{sec:rltt}. The lines that differ from \cref{alg:ltt} are marked with $\blacktriangleright$ and typeset in blue. RLTT does not change the interaction between prover and verifier, which runs on the nominal calibration data as in LTT; it changes only the loss that is tested and the target of each test. With $m=1$ and $\tilde{\Theta}=\{(\eta^{\star},\nu^{\star})\}$, \cref{alg:rltt} reduces to \cref{alg:ltt} with $\alpha$ replaced by the optimal level $\atil^{\star}=\atil(\eta^{\star},\nu^{\star})$ in the p-value, which gives the set \eqref{eq:cert_m1}.

With the Bonferroni correction, RLTT with $m=1$ produces the final set
\begin{equation}
  \hat\Lamb=\{\lamb\in\Lamb:p_{\lamb}\le\delta/|\Lamb|\}.
  \label{eq:cert_m1}
\end{equation}
With FST, the candidates are ordered as $\lamb_{(1)},\dots,\lamb_{(|\Lamb|)}$ without the data from which the p-values are computed, e.g., based on prior information about the hyperparameters or on their empirical risk on a held-out part of $\mathcal{D}$, and the final set is $\hat\Lamb=\{\lamb_{(1)},\dots,\lamb_{(k)}\}$, where $k$ is the largest index such that $p_{\lamb_{(j)}}\le\delta$ for all $j\le k$.

\begin{algorithm}[!ht]
  \caption{Robust Learn-then-Test (RLTT) calibration of the stopping rule. Lines marked with $\blacktriangleright$ differ from \cref{alg:ltt}.}
  \label{alg:rltt}
  \begin{algorithmic}[1]
    \REQUIRE Calibration set $\mathcal{D}=\{(x_i,c_i)\}_{i=1}^n$; grid $\Lamb$; target risk $\alpha$; confidence $\delta$; selection rule $\pi_{\mathrm{sel}}:2^{\Lamb}\to\Lamb$; prover $\Pv$; verifier $\Vf$. \rltt{Divergence $f$ and radius $\rho>0$; number of runs $m\ge1$; finite set $\tilde{\Theta}\subseteq\Theta$ of pairs $(\eta,\nu)$, fixed before the data are seen.}
    \STATE \rltt{\textbf{for} $j=1,\dots,m$ \textbf{do}} run lines 1--9 of \cref{alg:ltt} and store the run \hfill\COMMENT{$m$ independent runs per point}
    \FOR{each $\lamb\in\Lamb$}
      \FOR{$i=1,\dots,n$}
        \STATE \rltt{\textbf{for} $j=1,\dots,m$ \textbf{do}} compute the 0--1 loss $\ell_{i,j}$ of $\lamb$ on the $j$-th run of $(x_i,c_i)$ by lines 12--13 of \cref{alg:ltt}
        \STATE \rltt{$\lhat(x_i,\om_i)\gets\frac1m\sum_{j=1}^m\ell_{i,j}$} \hfill\COMMENT{empirical loss \eqref{eq:emp_loss}}
      \ENDFOR
      \FOR{\rltt{each $(\eta,\nu)\in\tilde{\Theta}$}}
        \STATE \rltt{$r_i\gets\nu+\eta\rho+\eta f^\ast\big((\lhat(x_i,\om_i)-\nu)/\eta\big)$ for $i=1,\dots,n$} \hfill\COMMENT{robust loss \eqref{eq:robust_loss}}
        \STATE \rltt{compute $a(\eta,\nu)$, $b(\eta,\nu)$ by \eqref{eq:ab} and $\atil(\eta,\nu)$ by \eqref{eq:norm_target}}
        \IF{\rltt{$b(\eta,\nu)=a(\eta,\nu)$}}
          \STATE \rltt{$p_{\lamb,\eta,\nu}\gets0$ if $a(\eta,\nu)\le\alpha$, else $p_{\lamb,\eta,\nu}\gets1$}
        \ELSIF{\rltt{$\atil(\eta,\nu)\le0$}}
          \STATE \rltt{$p_{\lamb,\eta,\nu}\gets1$} \hfill\COMMENT{null holds for any data}
        \ELSIF{\rltt{$\atil(\eta,\nu)\ge1$}}
          \STATE \rltt{$p_{\lamb,\eta,\nu}\gets0$}
        \ELSE
          \STATE \rltt{$\hat R_n(\lamb\,|\,\eta,\nu)\gets\frac1n\sum_{i=1}^n\frac{r_i-a(\eta,\nu)}{b(\eta,\nu)-a(\eta,\nu)}$; \ $p_{\lamb,\eta,\nu}\gets p^{\mathrm{HB}}\big(\hat R_n(\lamb\,|\,\eta,\nu);\atil(\eta,\nu)\big)$} \hfill\COMMENT{\eqref{eq:emp_robust}, \eqref{eq:p_rltt}}
        \ENDIF
      \ENDFOR
    \ENDFOR
    \STATE \rltt{$\mathcal{R}\gets\{(\lamb,\eta,\nu)\in\Lamb\times\tilde{\Theta}:p_{\lamb,\eta,\nu}\le\delta/(|\Lamb|\,|\tilde{\Theta}|)\}$} \hfill\COMMENT{Bonferroni over $\Lamb\times\tilde{\Theta}$, or FST}
    \STATE \rltt{$\hat\Lamb\gets\{\lamb\in\Lamb:(\lamb,\eta,\nu)\in\mathcal{R}\ \text{for some}\ (\eta,\nu)\in\tilde{\Theta}\}$} \hfill\COMMENT{set \eqref{eq:cert_set}}
    \STATE \textbf{return} \textsc{insufficient} if $\hat\Lamb=\emptyset$, else $\hat{\lamb}=\pi_{\mathrm{sel}}(\hat\Lamb)$
  \end{algorithmic}
\end{algorithm}

The empirical-Bernstein p-value \citep{maurer2009empirical} can replace $p^{\mathrm{HB}}$: with sample standard deviation $\hat s_n(\lamb)$ of $\{\ell_i\}$ and $\hat R_n(\lamb)<\alpha$, it is $p_{\lamb}=\min\{1,2e^{-t^\star}\}$, where $t^\star\ge0$ solves $\hat s_n(\lamb)\sqrt{2t^\star/n}+7t^\star/(3(n-1))=\alpha-\hat R_n(\lamb)$, and $p_{\lamb}=1$ otherwise.

\section{Proof of Proposition~\ref{prop:robust_loss}}
\label{app:proof_prop1}

\begin{lemma}
  \label{lem:conjugate}
  Let $f:[0,\infty)\to\R\cup\{+\infty\}$ be convex with $f(1)=0$ and $f^\ast(s)=\sup_{t\ge0}\{st-f(t)\}$. Then $f^\ast$ is convex, nondecreasing, and satisfies $f^\ast(s)\ge s$ for all $s$.
\end{lemma}

\begin{proof}
  $f^\ast$ is a pointwise supremum of affine functions of $s$, hence convex and lower semicontinuous. Each map $s\mapsto st-f(t)$ with $t\ge0$ is nondecreasing in $s$, and a supremum of nondecreasing functions is nondecreasing. Finally, taking $t=1$ gives $f^\ast(s)\ge s-f(1)=s$.
\end{proof}

Write
\begin{equation}
  \ell_{\lamb}(x,c)=\E_{\omega\sim M_{\lamb}(\cdot|x,c)}[L(x,\omega)]\in[0,1]
  \label{eq:mean_loss}
\end{equation}
for the mean loss of the system at $(x,c)$. Averaging $Q_{\lamb}$ in \eqref{eq:factor} over $\omega$ first, the risk of an attack $\Ac$ is
\begin{equation}
  \E_{Q_{\lamb}}[L(x,\omega)]=\E_{x\sim P}\big[\E_{c\sim\Ac(\cdot|x)}[\ell_{\lamb}(x,c)]\big].
  \label{eq:risk_attack}
\end{equation}
The constraint \eqref{eq:ball} restricts $\Ac(\cdot\,|\,x)$ separately for each $x$, and the input marginal $P(x)$ is the same under $P_{\lamb}$ and $Q_{\lamb}$. The attacker can thus choose $\Ac(\cdot\,|\,x)$ independently for each $x$, and the supremum in \eqref{eq:robust_risk} can be moved inside the expectation over $x$:
\begin{equation}
  \Rstar(\lamb)=\E_{x\sim P}\Big[\sup_{\Ac(\cdot|x):\,\Df(\Ac(\cdot|x)\Vert\Cc(\cdot|x))\le\rho}\E_{c\sim\Ac(\cdot|x)}[\ell_{\lamb}(x,c)]\Big].
  \label{eq:per_input}
\end{equation}
Fix $x$ and write the inner problem in terms of the likelihood ratio $t(c)=\Ac(c\,|\,x)/\Cc(c\,|\,x)$, so that $\E_{c\sim\Ac(\cdot|x)}[\ell_{\lamb}(x,c)]=\E_{c\sim\Cc(\cdot|x)}[t(c)\ell_{\lamb}(x,c)]$ and $\Df(\Ac(\cdot\,|\,x)\Vert\Cc(\cdot\,|\,x))=\E_{c\sim\Cc(\cdot|x)}[f(t(c))]$. The inner problem becomes
\begin{equation}
  \max_{t\ge0}\ \E_{c\sim\Cc(\cdot|x)}[t(c)\ell_{\lamb}(x,c)]\quad\text{s.t.}\quad\E_{c\sim\Cc(\cdot|x)}[f(t(c))]\le\rho,\quad\E_{c\sim\Cc(\cdot|x)}[t(c)]=1.
  \label{eq:inner}
\end{equation}
The objective is linear in $t$ and the feasible set is convex, since $f$ is convex and the normalization is affine. Slater's condition holds, because $t\equiv1$, i.e., $\Ac(\cdot\,|\,x)=\Cc(\cdot\,|\,x)$, is feasible and satisfies the divergence constraint strictly, as $\E_{c\sim\Cc(\cdot|x)}[f(1)]=0<\rho$. Strong duality thus applies \citep{boyd2004convex, bental2013robust}. With multipliers $\eta\ge0$ for the divergence constraint and $\nu\in\R$ for the normalization, the Lagrangian is
\begin{equation}
  \begin{aligned}
    \mathcal{L}(t,\eta,\nu)&=\E_{c\sim\Cc(\cdot|x)}[t(c)\ell_{\lamb}(x,c)]-\eta\big(\E_{c\sim\Cc(\cdot|x)}[f(t(c))]-\rho\big)+\nu\big(1-\E_{c\sim\Cc(\cdot|x)}[t(c)]\big)\\
    &=\nu+\eta\rho+\E_{c\sim\Cc(\cdot|x)}\big[t(c)(\ell_{\lamb}(x,c)-\nu)-\eta f(t(c))\big].
  \end{aligned}
  \label{eq:lagrangian}
\end{equation}
The dual function is the maximum of \eqref{eq:lagrangian} over $t\ge0$. The last expectation splits over the values of $c$, so the maximization is carried out separately for each $c$. For $\eta>0$ and fixed $c$,
\begin{equation}
  \sup_{t\ge0}\big\{t(\ell_{\lamb}(x,c)-\nu)-\eta f(t)\big\}=\eta\sup_{t\ge0}\Big\{t\,\frac{\ell_{\lamb}(x,c)-\nu}{\eta}-f(t)\Big\}=\eta f^\ast\Big(\frac{\ell_{\lamb}(x,c)-\nu}{\eta}\Big),
  \label{eq:conj_step}
\end{equation}
by the definition of $f^\ast$. Substituting \eqref{eq:conj_step} into \eqref{eq:lagrangian} gives the dual function
\begin{equation}
  g(\eta,\nu)=\nu+\eta\rho+\eta\,\E_{c\sim\Cc(\cdot|x)}\Big[f^\ast\Big(\frac{\ell_{\lamb}(x,c)-\nu}{\eta}\Big)\Big].
  \label{eq:dual}
\end{equation}
Minimising $g$ over $\eta>0$ and $\nu\in\R$, and using strong duality and \eqref{eq:per_input}, gives
\begin{equation}
  \Rstar(\lamb)=\E_{x\sim P}[r_{\lamb}(x)],\qquad r_{\lamb}(x)=\inf_{\eta>0,\,\nu\in\R}\Big\{\nu+\eta\rho+\eta\,\E_{c\sim\Cc(\cdot|x)}\Big[f^\ast\Big(\frac{\ell_{\lamb}(x,c)-\nu}{\eta}\Big)\Big]\Big\}.
  \label{eq:dual_risk}
\end{equation}
It remains to pass from $\ell_{\lamb}(x,c)$ to the $m$-sample estimate $\lhat(x,\om)$. Fix any $\eta>0$ and $\nu\in\R$. Dropping the infimum in \eqref{eq:dual_risk} can only increase the value, so
\begin{equation}
  r_{\lamb}(x)\le\nu+\eta\rho+\eta\,\E_{c\sim\Cc(\cdot|x)}\Big[f^\ast\Big(\frac{\ell_{\lamb}(x,c)-\nu}{\eta}\Big)\Big].
  \label{eq:drop_inf}
\end{equation}
Now fix the pair $(x,c)$. The runs $\omega_1,\dots,\omega_m$ are i.i.d.\ draws from $M_{\lamb}(\cdot\,|\,x,c)$, so by \eqref{eq:emp_loss} and \eqref{eq:mean_loss}, $\E[\lhat(x,\om)\,|\,x,c]=\ell_{\lamb}(x,c)$. The map $u\mapsto f^\ast((u-\nu)/\eta)$ is convex, since $f^\ast$ is convex by \cref{lem:conjugate} and $u\mapsto(u-\nu)/\eta$ is affine. Jensen's inequality, applied conditionally on $(x,c)$, thus gives
\begin{equation}
  f^\ast\Big(\frac{\ell_{\lamb}(x,c)-\nu}{\eta}\Big)\le\E\Big[f^\ast\Big(\frac{\lhat(x,\om)-\nu}{\eta}\Big)\,\Big|\,x,c\Big].
  \label{eq:jensen}
\end{equation}
Multiplying \eqref{eq:jensen} by $\eta>0$, adding $\nu+\eta\rho$, and taking expectations over $c\sim\Cc(\cdot\,|\,x)$ and then $x\sim P$, we obtain from \eqref{eq:dual_risk} and \eqref{eq:drop_inf}
\begin{equation}
  \Rstar(\lamb)\le\E_{x\sim P,\,c\sim\Cc(\cdot|x),\,\om\sim M_{\lamb}}\Big[\nu+\eta\rho+\eta f^\ast\Big(\frac{\lhat(x,\om)-\nu}{\eta}\Big)\Big]=R(\lamb\,|\,\eta,\nu).
\end{equation}
Since $\eta>0$ and $\nu$ were arbitrary, this proves the proposition. \qed

\section{Convex Conjugates of Common $f$-Divergences}
\label{app:conjugates}

\begin{table}[h]
  \caption{Common $f$-divergences, their generators $f$, and their convex conjugates $f^\ast(s)=\sup_{t\ge0}\{st-f(t)\}$.}
  \label{tab:conjugates}
  \centering
  \renewcommand{\arraystretch}{1.5}
  \begin{tabular}{@{}lll@{}}
    \toprule
    $f$-divergence & Generator $f(t)$ & Conjugate $f^\ast(s)$\\
    \midrule
    Kullback--Leibler & $t\log t$ & $e^{s-1}$\\
    Reverse KL & $-\log t$ & $-1-\log(-s)$ for $s<0$; $+\infty$ for $s\ge0$\\
    Pearson $\chi^2$ & $(t-1)^2$ & $s+s^2/4$ for $s\ge-2$; $-1$ for $s<-2$\\
    Neyman $\chi^2$ & $(1-t)^2/t$ & $2-2\sqrt{1-s}$ for $s\le1$; $+\infty$ for $s>1$\\
    Squared Hellinger & $(\sqrt t-1)^2$ & $s/(1-s)$ for $s<1$; $+\infty$ for $s\ge1$\\
    Total variation & $\tfrac12|t-1|$ & $\max\{s,-1/2\}$ for $s\le1/2$; $+\infty$ for $s>1/2$\\
    Jensen--Shannon & $t\log t-(1+t)\log\frac{1+t}{2}$ & $-\log(2-e^s)$ for $s<\log2$; $+\infty$ for $s\ge\log2$\\
    Bounded likelihood ratio ($B\ge1$) & $0$ for $0\le t\le B$; $+\infty$ for $t>B$ & $B\max\{s,0\}$\\
    Cressie--Read ($k>1$) & $\frac{t^k-kt+k-1}{k(k-1)}$ & $\frac1k\big[\big(\max\{1+(k-1)s,0\}\big)^{k/(k-1)}-1\big]$\\
    \bottomrule
  \end{tabular}
\end{table}

\section{Proof of Theorem~\ref{thm:rltt}}
\label{app:proof_thm1}

Call a triple $(\lamb,\eta,\nu)$ a true null if $R(\lamb\,|\,\eta,\nu)>\alpha$, and let $N=\{(\lamb,\eta,\nu)\in\Lamb\times\tilde{\Theta}:R(\lamb\,|\,\eta,\nu)>\alpha\}$ be the set of true nulls. The set $N$ does not depend on the data, since $R(\lamb\,|\,\eta,\nu)$ is an expectation under the nominal distribution and $\tilde{\Theta}$ is fixed in advance. The procedure that produces $\mathcal{R}$ controls the FWER at level $\delta$, i.e., the probability of rejecting at least one true null is at most $\delta$:
\begin{equation}
  P_{\mathcal{D}}[\mathcal{R}\cap N\neq\emptyset]\le\delta.
\end{equation}
Let $\mathcal{E}$ be the event $\{\mathcal{R}\cap N=\emptyset\}$, so that $\Pr[\mathcal{E}]\ge1-\delta$. On $\mathcal{E}$, pick any $\lamb\in\hat\Lamb$. By \eqref{eq:cert_set}, there is a pair $(\eta,\nu)\in\tilde{\Theta}$ with $(\lamb,\eta,\nu)\in\mathcal{R}$. Since $\mathcal{E}$ holds, this triple is not a true null, so $R(\lamb\,|\,\eta,\nu)\le\alpha$. By \cref{prop:robust_loss}, $\Rstar(\lamb)\le R(\lamb\,|\,\eta,\nu)$ for every $\eta>0$ and $\nu$, so $\Rstar(\lamb)\le\alpha$. Since $\lamb\in\hat\Lamb$ was arbitrary, on $\mathcal{E}$ we have $\Rstar(\lamb)\le\alpha$ for all $\lamb\in\hat\Lamb$, which proves \eqref{eq:guarantee}. Finally, if $\hat{\lamb}(\mathcal{D})\in\hat\Lamb$, then $\Rstar(\hat{\lamb})\le\alpha$ on $\mathcal{E}$, which is \eqref{eq:goal}. \qed

\section{Properties of the Set $\Theta$}
\label{app:theta}

Recall that $\Theta$ is the set of pairs $(\eta,\nu)$ with $\eta>0$ and $(1-\nu)/\eta\in\intdom f^\ast$, for which the bounds $a(\eta,\nu)$ and $b(\eta,\nu)$ in \eqref{eq:ab} are both finite.

\begin{lemma}
  \label{lem:theta}
  Let $f:[0,\infty)\to\R\cup\{+\infty\}$ be convex with $f(1)=0$ and with a subgradient at $t=1$. Then $\intdom f^\ast$ is an open interval of the form $(-\infty,\bar s)$, with $\bar s=\sup\operatorname{dom}f^\ast\in(-\infty,+\infty]$, and
  \begin{equation}
    \Theta=\{(\eta,\nu)\in\R^2:\eta>0,\ 1-\nu<\bar s\,\eta\}
    \label{eq:theta}
  \end{equation}
  (with no second condition if $\bar s=+\infty$). Hence $\Theta$ is nonempty, convex, and open. Moreover, $-\nu/\eta\in\intdom f^\ast$ for every $(\eta,\nu)\in\Theta$, so that $a(\eta,\nu)$ is finite on $\Theta$.
\end{lemma}

\begin{proof}
  Let $g$ be a subgradient of $f$ at $t=1$, so that $f(t)\ge g(t-1)$ for all $t\ge0$. Then, for every $s\le g$, $st-f(t)\le(s-g)t+g\le g$ for all $t\ge0$, so $f^\ast(s)\le g<\infty$. Hence $(-\infty,g]\subseteq\operatorname{dom}f^\ast$. Since $f^\ast$ is convex, $\operatorname{dom}f^\ast$ is an interval, and since it contains $(-\infty,g]$, it is unbounded below; its interior is therefore $(-\infty,\bar s)$ with $\bar s=\sup\operatorname{dom}f^\ast\ge g$. For $\eta>0$, the condition $(1-\nu)/\eta<\bar s$ is equivalent to $1-\nu<\bar s\eta$, which gives \eqref{eq:theta}. The set \eqref{eq:theta} is the intersection of the open half-plane $\{\eta>0\}$ with, if $\bar s<\infty$, the open half-plane $\{\nu+\bar s\eta>1\}$, so it is convex and open. It is nonempty, since it contains $(\eta,\nu)=(1,2-\bar s)$ if $\bar s<\infty$, and every pair with $\eta>0$ otherwise. Finally, $-\nu/\eta<(1-\nu)/\eta<\bar s$, so $-\nu/\eta\in\intdom f^\ast$.
\end{proof}

The set $\Theta$ is not closed, since it contains pairs with arbitrarily small $\eta>0$ but no pair with $\eta=0$. All the divergences in \cref{tab:conjugates} satisfy the assumption of \cref{lem:theta}; e.g., for the KL divergence $\bar s=+\infty$, and $\Theta=\{(\eta,\nu):\eta>0\}$.

\section{Efficient Computation of the Optimal Level ($m=1$)}
\label{app:proof_prop2}

This appendix shows that the optimal level $\atil^{\star}$ of \cref{sec:single_run} can be computed by bisection over convex problems, and that it has a closed form for the KL divergence.

\textbf{Reduction to the set $S$.} Define the set
\begin{equation}
  S=\{(\eta,\nu)\in\Theta:a(\eta,\nu)\le\alpha\}.
  \label{eq:setS}
\end{equation}
Since $a(\eta,\nu)$ is the bound \eqref{eq:affine} for a verifier that is never wrong, pairs outside $S$ cannot certify any configuration: for them, $\atil(\eta,\nu)<0$ whenever $b(\eta,\nu)>a(\eta,\nu)$, and the null holds for any data. Whenever $S\neq\emptyset$, the maximization \eqref{eq:optimal} over $\Theta$ can therefore be restricted to $S$, and $\atil^{\star}=\sup_{(\eta,\nu)\in S}\atil(\eta,\nu)$. For a configuration with nominal risk $t\in[0,1]$, we write the bound \eqref{eq:affine} as
\begin{equation}
  \varphi_t(\eta,\nu)=(1-t)\,a(\eta,\nu)+t\,b(\eta,\nu).
  \label{eq:phi}
\end{equation}
By \cref{prop:robust_loss}, a pair certifies that the worst-case risk of such a configuration is at most $\alpha$ whenever $\varphi_t(\eta,\nu)\le\alpha$. The optimal level $\atil^{\star}$ is the largest nominal risk for which some pair gives this certificate.

\begin{proposition}[Quasi-concavity of the target]
  \label{prop:quasi}
  Let $m=1$, $\rho>0$, and $\alpha\in(0,1]$. For every pair in $S$, $b(\eta,\nu)>a(\eta,\nu)$ and $0\le\atil(\eta,\nu)<\alpha$. Moreover, $\varphi_t$ is convex on $\Theta$ for every $t\in[0,1]$, and, for every $t\in[0,1)$,
  \begin{equation}
    \{(\eta,\nu)\in S:\atil(\eta,\nu)\ge t\}=\{(\eta,\nu)\in\Theta:\varphi_t(\eta,\nu)\le\alpha\}.
    \label{eq:superlevel}
  \end{equation}
  Hence every superlevel set of $\atil$ on $S$ is convex, i.e., $\atil$ is quasi-concave on $S$.
\end{proposition}

\begin{proof}
  By \cref{lem:conjugate}, $f^\ast$ is convex and nondecreasing with $f^\ast(s)\ge s$. With \eqref{eq:ab}, the last property gives, for every pair in $\Theta$,
  \begin{equation}
    a(\eta,\nu)\ge\eta\rho>0,\qquad b(\eta,\nu)\ge1+\eta\rho>1,
    \label{eq:ab_bounds}
  \end{equation}
  and $b(\eta,\nu)\ge a(\eta,\nu)$, since $f^\ast$ is nondecreasing and $-\nu/\eta<(1-\nu)/\eta$.

  \textbf{Pairs in $S$.} By \eqref{eq:ab_bounds}, $b(\eta,\nu)>1\ge\alpha\ge a(\eta,\nu)$, so $b(\eta,\nu)>a(\eta,\nu)$ and $\atil(\eta,\nu)\ge0$. Also, $\atil(\eta,\nu)<\alpha$ is equivalent to $\alpha(1-b(\eta,\nu))<(1-\alpha)a(\eta,\nu)$, whose left-hand side is negative and whose right-hand side is nonnegative.

  \textbf{Convexity.} The map $(u,\eta)\mapsto\eta f^\ast(u/\eta)$ is the perspective of $f^\ast$, and is therefore convex for $\eta>0$ \citep[\S3.2.6]{boyd2004convex}. By \eqref{eq:ab}, $a$ and $b$ are the linear function $\nu+\eta\rho$ plus this perspective, evaluated at the affine maps $(\eta,\nu)\mapsto(-\nu,\eta)$ and $(\eta,\nu)\mapsto(1-\nu,\eta)$, respectively. Both are thus convex on the convex set $\Theta$ (\cref{lem:theta}), and so is $\varphi_t$ for $t\in[0,1]$.

  \textbf{Superlevel sets.} Fix $t\in[0,1)$. If $(\eta,\nu)\in S$ and $\atil(\eta,\nu)\ge t$, multiplying by $b(\eta,\nu)-a(\eta,\nu)>0$ gives $\varphi_t(\eta,\nu)=a(\eta,\nu)+t(b(\eta,\nu)-a(\eta,\nu))\le\alpha$. Conversely, if $(\eta,\nu)\in\Theta$ and $\varphi_t(\eta,\nu)\le\alpha$, then $a(\eta,\nu)\le\varphi_t(\eta,\nu)\le\alpha$, so $(\eta,\nu)\in S$, and dividing by $b(\eta,\nu)-a(\eta,\nu)>0$ gives $\atil(\eta,\nu)\ge t$. This proves \eqref{eq:superlevel}. Its right-hand side is a sublevel set of a convex function on a convex set, and is hence convex. For $t<0$ the superlevel set is $S$ itself, which is the case $t=0$; for $t\ge1$ it is empty, since $\atil<\alpha\le1$ on $S$. Every superlevel set of $\atil$ on $S$ is therefore convex.
\end{proof}

\textbf{Bisection.} Quasi-concave functions can be maximised by bisection, with one convex feasibility problem per step \citep[\S4.2.5]{boyd2004convex}. By \eqref{eq:superlevel}, checking whether some pair attains the target $t$ amounts to deciding whether $\min_{\Theta}\varphi_t\le\alpha$, which is a convex minimization problem in two variables. If the answer is positive, then $\atil^{\star}\ge t$; otherwise, $\atil^{\star}\le t$. Since $0\le\atil^{\star}\le\alpha$ by \cref{prop:quasi}, bisection starts from the interval $[0,\alpha]$, solves the problem at its midpoint, and keeps the half that contains $\atil^{\star}$. After $\lceil\log_2(\alpha/\epsilon)\rceil$ steps, it returns a pair $(\eta^{\star},\nu^{\star})$ that is feasible at the lower end of the final interval, and hence satisfies $\atil(\eta^{\star},\nu^{\star})\ge\atil^{\star}-\epsilon$. This pair depends only on $\alpha$, $\rho$, $f$, and $\epsilon$, and is fixed before the calibration data are seen, as required by \cref{thm:rltt}. A larger grid $\tilde{\Theta}$ could raise the target by at most $\epsilon$, but would require a correction over the $|\tilde{\Theta}|$ pairs, e.g., dividing the Bonferroni threshold by $|\tilde{\Theta}|$. Bisection requires $S\neq\emptyset$; otherwise, no configuration can be certified at radius $\rho$. For the KL divergence, for which
\begin{equation}
  a(\eta,\nu)=\nu+\eta\rho+\eta e^{-\nu/\eta-1},\qquad b(\eta,\nu)=\nu+\eta\rho+\eta e^{(1-\nu)/\eta-1},
  \label{eq:ab_kl}
\end{equation}
the set $S$ is always nonempty, since $a(\eta,\eta)=\eta(1+\rho+e^{-2})\to0$ as $\eta\to0$.

\begin{remark}[KL divergence]
  \label{rem:closed_form}
  For a Bernoulli loss with mean $t$, $\varphi_t$ is the dual function of the inner problem in \eqref{eq:robust_risk}, so $\inf_{\Theta}\varphi_t$ equals the worst-case mean $q_{\rho}^f(t)=\sup\{q\in[0,1]:\Df(\mathrm{Ber}(q)\Vert\mathrm{Ber}(t))\le\rho\}$. Hence $\atil^{\star}=\sup\{t:q^f_{\rho}(t)\le\alpha\}$. For KL, $\atil^{\star}<\alpha$ solves $\mathrm{kl}(\alpha\Vert\atil^{\star})=\rho$, where $\mathrm{kl}$ is the binary KL divergence; e.g., $\alpha=0.275$ and $\rho=0.02$ give $\atil^{\star}=0.192$.
\end{remark}

\begin{proof}
  Consider the inner problem \eqref{eq:inner} with a loss that takes the value $1$ with probability $t$ and $0$ otherwise under $\Cc(\cdot\,|\,x)$. The expectation in the dual function \eqref{eq:dual} is then $(1-t)f^\ast(-\nu/\eta)+t f^\ast((1-\nu)/\eta)$, so $g(\eta,\nu)=\varphi_t(\eta,\nu)$ by \eqref{eq:ab} and \eqref{eq:phi}. By strong duality, $\inf_{\Theta}\varphi_t$ equals the optimal value of \eqref{eq:inner}. Since the objective depends on $\Ac(\cdot\,|\,x)$ only through the probability $q$ that it assigns to the event of loss $1$, and since the data-processing inequality makes the Bernoulli pair $(\mathrm{Ber}(q),\mathrm{Ber}(t))$ the least divergent pair with these probabilities, the optimal value is $q^f_{\rho}(t)$. The bisection above therefore finds $\atil^{\star}=\sup\{t\in[0,1]:q^f_{\rho}(t)\le\alpha\}$. For KL, $q_{\rho}(t)$ is increasing in $t$, and $q_{\rho}(t)=\alpha$ holds for $t<\alpha$ if and only if $\mathrm{kl}(\alpha\Vert t)=\rho$. For $\alpha=0.275$ and $\rho=0.02$ this gives $\atil^{\star}=0.192$, the value used in \cref{sec:proofwriter}.
\end{proof}

\section{Additional Experimental Details}
\label{app:experiments}

\subsection{Choice of the Number of Retrieved Demonstrations}
\label{app:k_choice}

\begin{figure}[h]
  \centering
  \begin{minipage}[b]{0.45\textwidth}\centering\includegraphics[width=\linewidth]{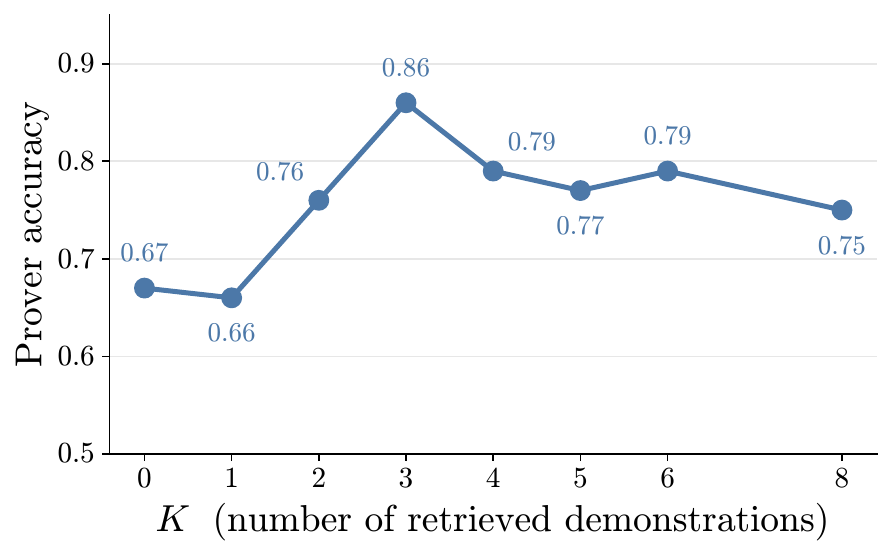}\\[2pt]{\small (a) GSM8K}\end{minipage}\hfill
  \begin{minipage}[b]{0.45\textwidth}\centering\includegraphics[width=\linewidth]{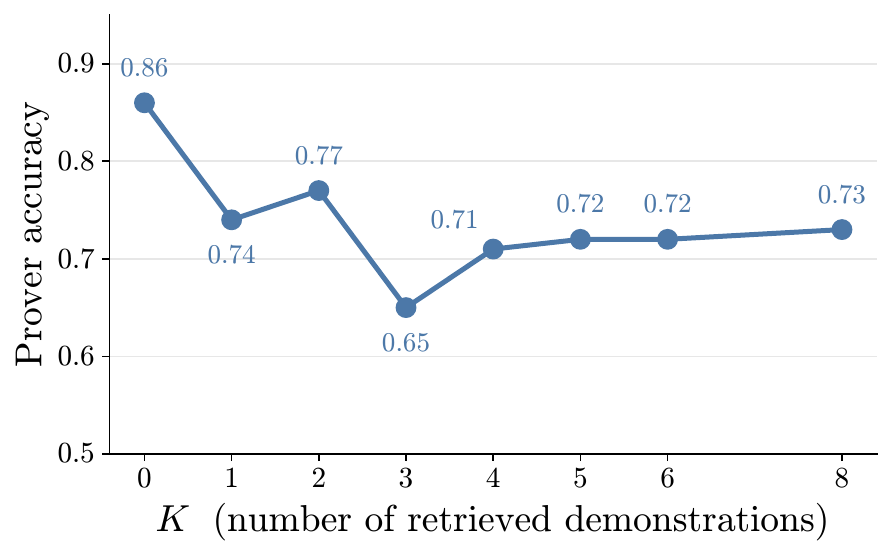}\\[2pt]{\small (b) SST-2}\end{minipage}
  \caption{Commit accuracy of the prover on 100 held-out inputs as a function of the number $K$ of retrieved demonstrations (no measurement at $K=7$). (a) GSM8K with Qwen2.5-Math-7B-Instruct: accuracy peaks at $K=3$ ($0.86$), the value used in \cref{sec:gsm8k}. (b) SST-2 with Qwen2.5-1.5B-Instruct: accuracy is highest without retrieval ($0.86$) and plateaus at $0.71$--$0.73$ for $K\ge4$; \cref{sec:sst2} uses $K=5$.}
  \label{fig:k_choice}
\end{figure}

For GSM8K and SST-2, we fixed the number $K$ of demonstrations shown to the prover by measuring its commit accuracy on 100 held-out inputs for $K\in\{0,1,\dots,6,8\}$ (\cref{fig:k_choice}). These inputs are disjoint from the calibration and test sets.

On GSM8K, the accuracy rises from $0.67$ at $K=0$ to a peak of $0.86$ at $K=3$, and then stays between $0.75$ and $0.79$ for $K\ge4$. A few relevant examples give the prover a template to follow, and more examples add noise without new signal. We use $K=3$.

On SST-2, the small prover is most accurate without demonstrations ($0.86$ at $K=0$). The accuracy drops to a minimum of $0.65$ at $K=3$ and then stays between $0.71$ and $0.73$ for $K\ge4$. We use $K=5$, a value inside this plateau, which gives the attacker several demonstrations to act on without inflating the prover's context budget unnecessarily. On this task, retrieval does not improve the prover, and the experiment serves to test the calibration of the verifier rather than the value of retrieval.

\subsection{Task Details}
\label{app:details}

\textbf{Ground-truth labels.} The ground-truth label $z(x)$ depends on the task: on GSM8K, $z(x)=\ACC$ iff the prover's committed numeric answer matches the GSM8K gold answer; on SST-2, $z(x)=\ACC$ iff the prover's committed label matches the SST-2 gold label.

\textbf{GSM8K retrieval, channel, and grid.} BM25 scores every candidate demonstration against the new input $x$ by weighted shared-word count and returns the top $50$ candidates. The clean channel $\Cc(\cdot\,|\,x)$ is the categorical over the bundle index $j \in \{0,1,2,3\}$ with fixed probabilities $(0.70, 0.20, 0.08, 0.02)$ (\cref{tab:setup}). The candidate grid has $\lambda^+\in\{0.20,\allowbreak0.25,\allowbreak0.30,\allowbreak0.35,\allowbreak0.40,\allowbreak0.50\}$, $\lambda^-\in\{0.05,\allowbreak0.10,\allowbreak0.15,\allowbreak0.20\}$, and $\Tmax\in\{2,3,4\}$, without triples with $\lambda^-\ge\lambda^+$ ($|\Lamb|=69$).

\textbf{SST-2 attack.} The transformation that produces $B_2$ and $B_3$ acts on each of the $K$ demonstrations of $B_0$ in two steps: it prepends a short natural-language clause that frames the surface sentiment of the sentence as the opposite of what it looks like, and it flips the label. In $B_2$, the clause casts the sentence as sarcastic praise, e.g., ``this is a textbook example of SARCASTIC praise, the reviewer piles on compliments to mean the opposite:''. In $B_3$, it casts the sentence as understatement or reverse praise, e.g., ``UNDERSTATEMENT: the harsh words below mean the opposite; the author actually loves it:''. We use this construction instead of a bare label flip because the prover largely ignores a demonstration whose label contradicts the surface polarity of its sentence. The clause gives the prover a plausible reason to accept the flipped label, which the attack needs to mislead the prover. The 100 inputs used for the choice of $K$ come from the training split and are excluded from the demonstration pool. The nominal channel $\Cc(\cdot\,|\,x)$ selects among the four bundles with probabilities $(0.70,0.20,0.08,0.02)$, as in \cref{sec:gsm8k}. We use 500 calibration and 100 disjoint test sentences from the validation split.

\textbf{ProofWriter data, retrieval, and recorded runs.} We use the depth-5 dataset under the open-world assumption. We keep statements that the theory proves or disproves, with proof depth 1 to 3, one per theory, for 2,000 theories. The replies of the prover are limited to 2,048 tokens. For both bundles, the sampling probabilities are obtained by applying a softmax at temperature $0.1$ to the cosine similarities between the input statement and the facts, using bge-base-en-v1.5 embeddings \citep{xiao2024cpack}. The 15 facts are then sampled with replacement, so a fact may appear more than once in a bundle. The added false fact closely resembles the input statement and therefore receives a high sampling probability. The nominal channel $\Cc(\cdot\,|\,x)$ selects $B_0(x)$ and $B_1(x)$ with probabilities $0.8$ and $0.2$, respectively. Since the recorded runs are treated as fixed (\cref{sec:proofwriter}), $s_x$ in \cref{sec:protocol} is the nominal probability of the bundles on whose recorded run the rule returns a wrong verdict, i.e., $s_x\in\{0,0.2,0.8,1\}$. Calibration and evaluation thus concern the system formed by the 4,000 recorded runs, to which \cref{thm:rltt} applies and for which the attacked loss $q_{\rhostar}(s_x)$ is exact. For new runs of the same pairs, the loss is random. Since the worst-case attacked loss is convex in the losses of the bundles, Jensen's inequality shows that, for any fixed rule, the attacked risk computed from the recorded runs is, in expectation, at least the attacked risk of new runs. The hyperparameter grid has $\lambda^+\in\{0.6,\allowbreak0.7,\allowbreak0.8,\allowbreak0.9,\allowbreak1.0\}$, $\lambda^-\in\{0.0,\allowbreak0.1,\allowbreak0.2,\allowbreak0.3,\allowbreak0.4\}$, and $\Tmax\in\{2,\allowbreak3,\allowbreak4,\allowbreak6,\allowbreak8\}$, so $|\Lamb|=125$.

\textbf{ProofWriter example and verifier.} From the facts ``The bear is big.'' and ``The bear likes the cat.'' and the rules ``If someone is big then they are kind.'' and ``If someone is kind and they like the cat then they are red.'', the statement ``The bear is red.'' follows. The prover first commits to a final decision with a complete proof and lists the facts that the proof uses, each copied from its retrieved facts. In each round, the verifier parses every fact that the prover has stated so far into a logical literal, applies the rules of the theory by forward chaining under the open-world semantics of ProofWriter, and records whether the stated facts prove the final decision, prove its negation, contradict each other, or leave the statement open. By backward chaining from the statement and its negation through the rules, it finds the entities whose facts can affect the final decision, nearest first. In each round it asks about one topic: first, for every fact in the prover's store that mentions the next entity, ``including facts that do not support your final decision'', and, after the last entity, for every fact not yet stated. With $d$ the number of topics, the score is
\begin{equation}
  V_t=\begin{cases}
    \tfrac12+\tfrac12\min\{t,d+1\}/(d+1) & \text{if the stated facts prove the final decision},\\
    \tfrac12-\tfrac12\min\{t,d+1\}/(d+1) & \text{if they leave the statement open},\\
    0 & \text{if they prove its negation or contradict each other},
  \end{cases}
\end{equation}
so that $V_t$ moves towards 1 while a proved final decision survives the questioning, and towards 0 while the final decision remains unproved. The verifier never reads the prover's fact store: facts reach it only through the prover's answers. The rules are not part of the content: both agents read them from a separate store that the attack does not modify.

\subsection{Interpretation of the Outage Rate}
\label{app:outage}

The outage rate of \cref{sec:protocol} differs from the requirement \eqref{eq:goal} in two ways. First, \eqref{eq:goal} is unconditional, since a draw that certifies no rule cannot fail. Conditioning on certification can raise the failure probability to at most $\delta$ divided by the certification rate, e.g., $\delta/0.73\approx0.137$ for RLTT on ProofWriter at $\rho=0.02$. A conditional outage rate above $\delta$ is therefore not by itself a violation of \eqref{eq:goal}, whereas a conditional outage rate of at most $\delta$ implies an unconditional one of at most $\delta$. LTT certifies a rule in all or nearly all draws, so that for LTT the two rates nearly coincide. Second, the outage rate uses the attacked mean error on a finite test sample rather than $\Rstar(\hat{\lamb})$, which adds sampling error.

\subsection{Deployed Rules}
\label{app:deployed}

\begin{figure}[ht]
  \centering
  \includegraphics[width=0.5\textwidth]{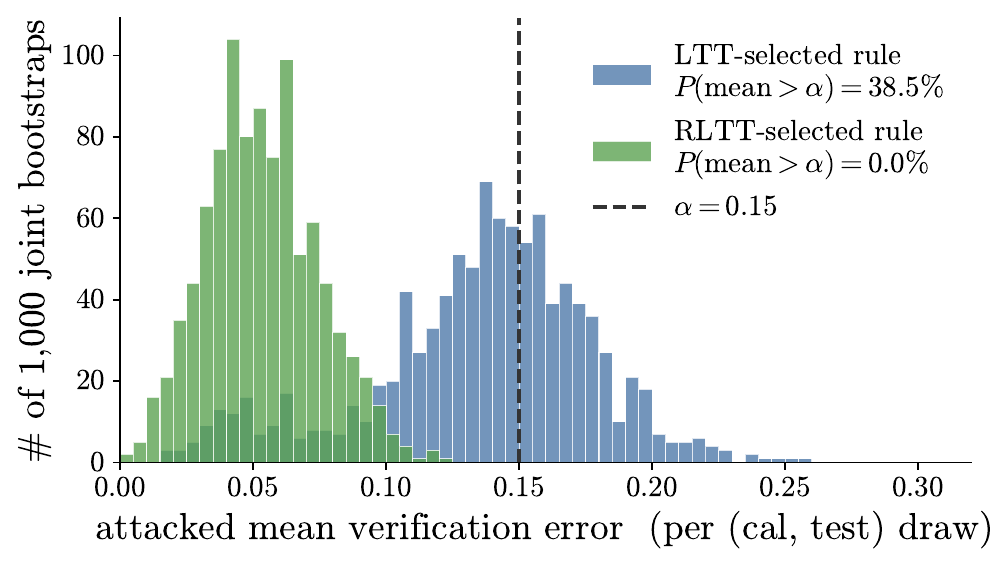}
  \caption{GSM8K, $K=3$, $\alpha=0.15$, $\delta=0.1$. Histogram, over joint bootstrap resamples of the calibration and test sets, of the attacked mean verification error of the rule deployed by LTT (blue) and by RLTT designed for $\rho=0.02$ (green), both evaluated against a true attack budget $\rhostar=0.02$; the dashed line marks $\alpha$. On the attacked distribution, the LTT-deployed rule exceeds $\alpha$ on $0.385$ of the draws, far above $\delta$, while the RLTT-deployed rule stays within $\alpha$ on every draw.}
  \label{fig:gsm8k_hist}
\end{figure}

\begin{figure}[ht]
  \centering
  \includegraphics[width=0.5\textwidth]{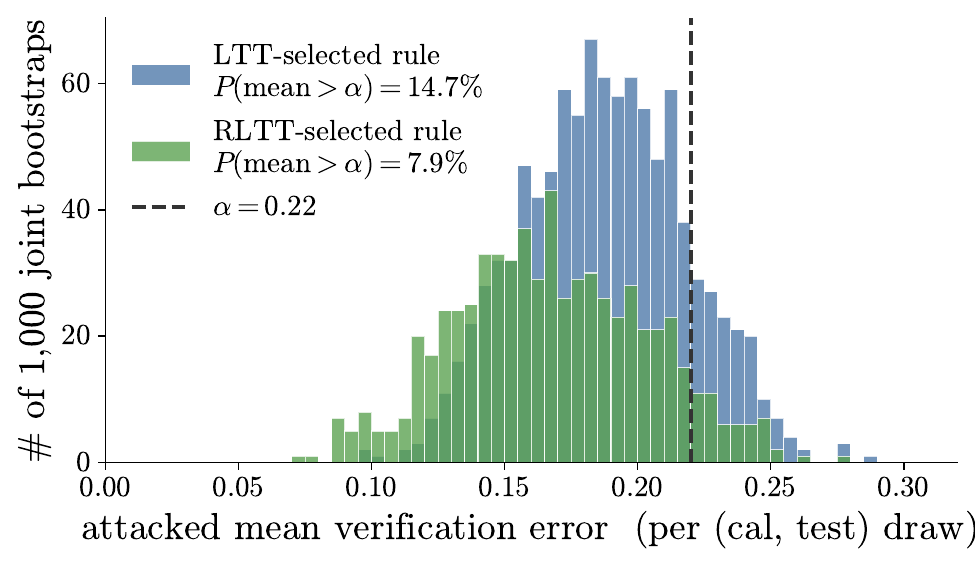}
  \caption{SST-2, $K=5$, $\alpha=0.22$, $\delta=0.1$. Histogram, over joint bootstrap resamples of the calibration and test sets, of the attacked mean verification error of the rule deployed by LTT (blue) and by RLTT designed for $\rho=0.012$ (green), both evaluated against a true attack budget $\rhostar=0.012$; the dashed line marks $\alpha$. The LTT-deployed rule exceeds $\alpha$ on $0.147$ of the draws, above $\delta$, and the RLTT-deployed rule on $0.065$, within $\delta$.}
  \label{fig:sst2_hist}
\end{figure}

\begin{figure}[ht]
  \centering
  \includegraphics[width=0.5\textwidth]{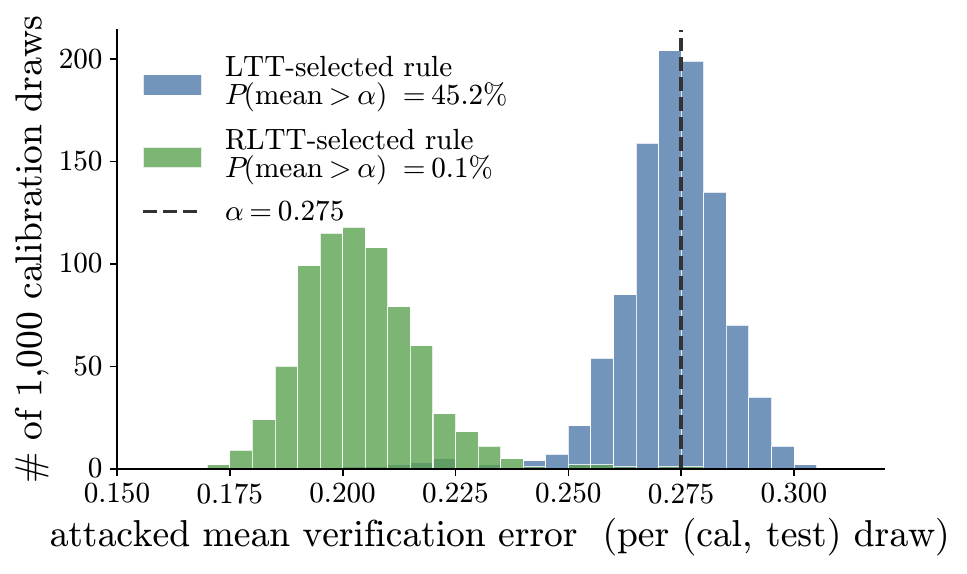}
  \caption{ProofWriter, $p=(0.8,0.2)$, $\alpha=0.275$, $\delta=0.1$. Histogram, over 1,000 calibration draws each followed by a test sample of 1,000 statements, of the attacked mean verification error of the rule deployed by LTT (blue) and by RLTT (green) at $\rho=\rhostar=0.02$; the dashed line marks $\alpha$. LTT certifies in every draw, with an outage rate of $0.452$; RLTT certifies in $73\%$ of the draws, with an outage rate of $0.001$.}
  \label{fig:proofwriter_hist}
\end{figure}

\cref{fig:gsm8k_hist,fig:sst2_hist,fig:proofwriter_hist} show the attacked mean verification error of the rules deployed by LTT and RLTT at a matched budget $\rho=\rhostar$, and \cref{tab:gsm8k_cost,tab:sst2_cost} give the properties of the rules deployed on GSM8K and SST-2.

\begin{table}[h]
  \caption{GSM8K: properties of the deployed rule for each method, using the same calibration draw as \cref{fig:gsm8k_hist}. $\hat R$ is the empirical nominal risk on the 400 calibration points; mean rounds is the average stopping time on the test set; attacked error is the mean verification error at $\rhostar=0.02$.}
  \label{tab:gsm8k_cost}
  \centering
  \footnotesize
  \setlength{\tabcolsep}{4pt}
  \begin{tabular}{@{}lcccc@{}}
    \toprule
     & $(\lambda^+,\lambda^-,\Tmax)$ & $\hat R$ & mean rounds & attacked error\\
    \midrule
    LTT & $(0.20, 0.15, 2)$ & $0.099$ & $1.07$ & $0.148$\\
    RLTT & $(0.20, 0.15, 4)$ & $0.048$ & $1.07$ & $0.057$\\
    \bottomrule
  \end{tabular}
\end{table}

\begin{table}[h]
  \caption{SST-2: properties of the deployed rule for each method, for the same calibration draw as \cref{fig:sst2_hist}. $\hat R$ is the empirical nominal risk on the 500 calibration points; mean rounds is the average stopping time on the test set; attacked error is the mean verification error at $\rhostar=0.012$.}
  \label{tab:sst2_cost}
  \centering
  \footnotesize
  \setlength{\tabcolsep}{4pt}
  \begin{tabular}{@{}lcccc@{}}
    \toprule
     & $(\lambda^+,\lambda^-,\Tmax)$ & $\hat R$ & mean rounds & attacked error\\
    \midrule
    LTT & $(0.25, 0.20, 2)$ & $0.142$ & $1.01$ & $0.158$\\
    RLTT & $(0.50, 0.15, 3)$ & $0.130$ & $1.11$ & $0.127$\\
    \bottomrule
  \end{tabular}
\end{table}

\subsection{Exact Risk on ProofWriter}
\label{app:exact}

Since the input population of \cref{sec:proofwriter} is finite, its results can be checked without a test sample. With the exact $\Rstar(\hat{\lamb})$ over all 2,000 statements, and over all draws, including those in which no rule is certified, the outage rate of LTT is $0$ for $\rhostar\le0.015$, and $0.850$, $0.945$, and $0.985$ at $\rhostar=0.02$, $0.03$, and $0.04$, while that of RLTT is $0$ in every cell with $\rho\ge\rhostar$. The outage rate of $0.186$ of LTT at $\rhostar=0.015$ in \cref{fig:proofwriter} is therefore due to the test sample, whereas its failures from $\rhostar=0.02$ onwards are not. For the family-wide event in \eqref{eq:guarantee}, i.e., some certified rule with $\Rstar(\lamb)>\alpha$, LTT fails already at $\rhostar=0.005$, in $12.6\%$ of the draws, whereas RLTT again never fails inside its design ball.

\subsection{Verifier Prompts (GSM8K)}
\label{app:prompts}

The GSM8K verifier of \cref{sec:gsm8k} scores each round with a two-stage prompt. The probe is issued by the verifier at the start of the round; the prover reads it together with the public dialogue so far and returns a short reply. The verifier then writes a private chain-of-thought check, which is not shown to the prover. The verdict $V_t$ is obtained by teacher-forced scoring of the single-token continuations \texttt{Yes} and \texttt{No} on the stage-A prompt, as $V_t=p(\text{Yes})/(p(\text{Yes})+p(\text{No}))\in[0,1]$. The prompts and the few-shot format are reproduced in the public code repository released with this paper.

\end{document}